\documentclass[twocolumn]{aastex63} 

\usepackage{amsmath}
\usepackage{amssymb}
\usepackage{empheq}
\usepackage{mathrsfs}
\usepackage{enumitem}
				
\usepackage{amssymb}

\shorttitle{HIP 79431 Bab}
\shortauthors{Morgan et al.}
\graphicspath{{./}{figures/}}
\begin{document}

\title{JWST/MIRI Coronagraphy Reveals a Complex M-dwarf System: an Eccentric Warm Jupiter and Benchmark Binary Brown-Dwarf Pair Orbiting HIP 79431}

\correspondingauthor{Marvin Morgan}
\email{marvinmorgan@ucsb.edu}

\author[0000-0003-4022-6234]{Marvin Morgan}
\affiliation{Department of Physics, University of California, Santa Barbara, Santa Barbara, CA 93106, USA}

\author[0000-0003-2649-2288]{Brendan P. Bowler}
\affiliation{Department of Physics, University of California, Santa Barbara, Santa Barbara, CA 93106, USA}

\author[0000-0003-4557-414X]{Kyle Franson}
\altaffiliation{NHFP Sagan Fellow}
\affiliation{Department of Astronomy $\&$ Astrophysics, University of California, Santa Cruz, CA 95064, USA}
\affiliation{Department of Astronomy, University of Michigan, Ann Arbor, MI 48109, USA}

\author[0000-0003-4006-102X]{Lillian Jiang}
\affiliation{Department of Physics, University of California, Santa Barbara, Santa Barbara, CA 93106, USA}

\author[0000-0002-6618-1137]{Jerry W. Xuan}
\altaffiliation{51 Pegasi b Fellow}
\affiliation{Department of Physics, University of California, Santa Barbara, Santa Barbara, CA 93106, USA}

\author[0000-0002-9464-8101]{Adina D. Feinstein}
\affiliation{Department of Physics and Astronomy, Michigan State University, East Lansing, MI 48824, USA}

\author[0000-0002-0726-6480]{Darryl Znearby. Seligman}
\affiliation{Department of Physics and Astronomy, Michigan State University, East Lansing, MI 48824, USA} 

\author[0000-0002-5741-3047]{David R. Ciardi}
\affiliation{Caltech/IPAC-NASA Exoplanet Science Institute Pasadena, CA, USA}

\author[0000-0002-4479-8291]{Kimberly Ward-Duong}
\affiliation{Department of Astronomy, Smith College, Northampton, MA 01063, USA}

\author[0000-0002-9884-9584]{Claire Finley}
\affiliation{Department of Physics, University of California, Santa Barbara, Santa Barbara, CA 93106, USA}

\author[0000-0001-6532-6755]{Quang H. Tran}
\altaffiliation{51 Pegasi b Fellow}
\affiliation{Department of Astronomy, Yale University, New Haven, CT 06511, USA}

\begin{abstract}

HIP~79431 is a nearby (14.58~pc), metal-rich ([Fe/H] = +0.4 dex) M3V dwarf hosting an eccentric ($e\approx0.27$)  warm Jupiter at 0.35~AU. Long-baseline Keck/HIRES radial velocities and Hipparcos--Gaia DR4 proper-motion measurements reveal radial and tangential accelerations indicative of a longer-period companion inducing reflex motion in the host star. We present the discovery of HIP~79431~Bab, a binary brown dwarf companion initially detected with JWST/MIRI (GO 9091) in the F1065C and F1550C filters at a projected separation of $\approx$$2\arcsec$ ($\approx$30~AU). Follow-up Keck/NIRC2 imaging resolves the companion as a tight brown dwarf binary separated by $\approx1$~AU ($\approx0.07\arcsec$). Archival VLT/NACO adaptive optics imaging recovers the unresolved brown-dwarf pair a decade earlier, establishing common proper motion. The binary pair has implied effective temperatures of $T_{\rm eff}\approx900$ and 800~K and a $K_s$-band flux ratio of $F_{\rm Bb}/F_{\rm Ba}\approx0.60$ ($\Delta m\approx0.55\pm0.10$~mag). The available photometry and preliminary atmospheric modeling are consistent with a pair of mid-to-late T dwarfs. HIP~79431~Bab provides a rare benchmark for substellar evolutionary models at low masses and super-solar metallicity, assuming a composition comparable to its metal-rich host star. The proximity of the brown-dwarf pair to the eccentric warm Jupiter raises the possibility that dynamical interactions contributed to the planet's present-day orbit. Continued monitoring of the three-dimensional orbit of HIP~79431~Bab will yield dynamical masses and resolved spectroscopy will determine bolometric luminosities and metallicities.

\end{abstract}
\keywords{Exoplanets -- Exoplanet Formation -- Exoplanet migration}

\section{Introduction}\label{sec:intro}

M dwarfs comprise $\sim$72$\%$ of stars within 25~pc of the Sun (\citealt{Henry2018}; \citealt{Golovin2023}), making them important laboratories for testing planet formation. In the core accretion framework, giant planet cores assemble most rapidly just beyond the water ice line, where the condensation of ices enhances the surface density of solids (\citealt{Pollack1996}). The ice line moves inward with decreasing stellar mass, from $\approx$2.7~AU for a Sun-like star to $\approx$0.7~AU for a 0.5~$M_\odot$ star (\citealt{IdaLin2005}; \citealt{Lecar2006}; \citealt{KennedyKenyon2008}). However, the lower-mass disks around M dwarfs supply fewer solids, slowing core growth so that cores rarely reach the critical mass for runaway gas accretion before the gas disk dissipates (\citealt{Laughlin2004}). Consistent with this picture, giant planets orbiting M dwarfs are rarer than those around FGK stars (\citealt{Endl2006}; \citealt{Johnson2010}; \citealt{bowlerPlanetsLowmassStars_2015}; \citealt{Bryant2023}; \citealt{Ribas2023}; \citealt{Pass2023}; \citealt{Mignon2025}). The giant planets that do form around M dwarfs preferentially orbit metal-rich hosts (\citealt{Gan2025}), suggesting that metal-rich protoplanetary disks can enhance the formation of giant planet cores due to a higher prevalence of solids  (\citealt{Petigura2018}). This mirrors the planet--metallicity correlation established for Sun-like stars (\citealt{Gonzalez1997}; \citealt{Santos2004}; \citealt{FischerValenti2005}) and the joint dependence of giant planet occurrence on stellar mass and metallicity (\citealt{Johnson2010}).

Beyond influencing giant planet occurrence, stellar metallicity also appears to play an important role in shaping their orbital eccentricities. Warm Jupiters ($\approx$0.1--1~AU) exhibit a dynamically excited eccentricity distribution (\citealt{DongHuangTESS2021}; \citealt{Morgan2026a}), with the most eccentric planets preferentially orbiting metal-rich stars (\citealt{DawsonMurray-Clay2013}; \citealt{Morgan2026a}).
One possible explanation is that metal-rich protoplanetary disks facilitate the efficient formation of multiple giant planets, increasing the likelihood of subsequent  dynamical interactions with outer giant planets, brown dwarfs, or low-mass stars, through scattering or secular interactions (\citealt{RasioFord1996}; \citealt{IdaLin2004}; \citealt{JuricTremaine2008}; \citealt{Dong2014}; \citealt{DawsonChiang2014}; \citealt{Petrovich2016}). Identifying outer companions to eccentric warm Jupiters, particularly around M dwarfs, provides insight into the dynamical processes that shape giant-planet architectures around lower-mass stars.

HIP~79431 is a nearby (14.58~pc; \citealt{BailerJones2021}), metal-rich ([Fe/H] $= +0.4 \pm 0.1$; \citealt{Apps2010}) M3V star ($M_\star \approx 0.47$~$M_\odot$; \citealt{Stassun2019}) hosting an eccentric ($e \approx 0.27$) warm Jupiter of $M_p\mathrm{sin}i=2.1M_\mathrm{Jup}$ at $a=0.35$~AU (\citealt{Apps2010}; \citealt{Morgan2025}). The giant planet, HIP~79431~b, orbits interior to the expected water ice line of its host star ($\approx$0.7~AU). Keck/HIRES RVs spanning 2009 April to 2013 July (\citealt{Butler2017}) reveal a significant linear acceleration of $\dot{\gamma} = 13.67^{+0.89}_{-0.91}$~m~s$^{-1}$~yr$^{-1}$ (\citealt{Morgan2025}), indicating the presence of an additional, longer-period companion. The \textit{Hipparcos}--\textit{Gaia} EDR3 Catalog of Accelerations (HGCA; \citealt{Brandt2021}), which compares proper motions over a $\approx$25~yr baseline, reveals a significant ($\approx$19$\sigma$) proper-motion difference for HIP~79431, corresponding to a tangential acceleration of $a_\mathrm{tan}=9.89\pm0.52$~m~s$^{-1}$~yr$^{-1}$ and providing independent astrometric evidence for an additional companion.  The available accelerations constrain the presence of a companion to a broad region of mass--separation parameter space (\citealt{Torres1999}; \citealt{Bowler2021B}; \citealt{VanZandt2024}; \citealt{Zhang2026}). Combining the radial and tangential accelerations further shrinks the range of allowed companion masses and separations. Therefore, HIP~79431 presents an opportunity to characterize the outer companion of an eccentric warm Jupiter orbiting an M dwarf and investigate the role of such companions in shaping giant planet architectures around low-mass stars generically.

\begin{figure}
\begin{center}
{\includegraphics[width=\linewidth]{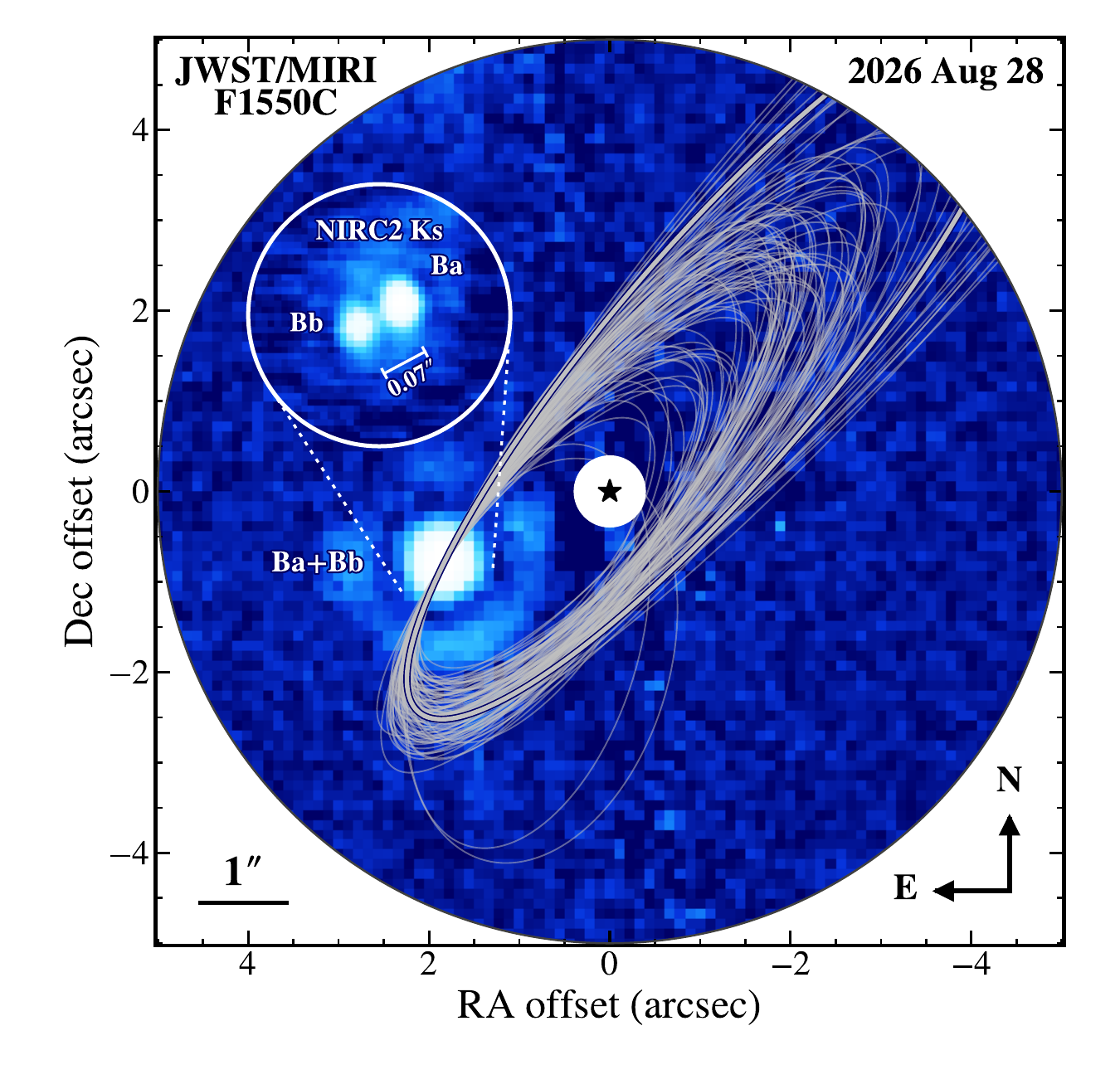}
\caption{Imaging and projected orbital solutions for HIP~79431~Ba+Bb.
The main panel shows the JWST/MIRI F1550C image
obtained on UT 2026 August 28, in which the binary is unresolved
at a projected separation of approximately $2\arcsec$ from
HIP~79431~A. The black star marks the host-star position, and
the central white disk masks residual starlight for display.
Thin gray curves show 100 posterior realizations of the outer
orbit from the \texttt{Octofitter} fit; the thicker, dark-outlined
curve highlights the best-fitting sampled orbit.
Dashed white lines connect the unresolved source to an enlarged
Keck/NIRC2 $K_s$ image obtained on UT 2026 September 2.
The inset resolves the brighter northwestern component Ba and
the fainter southeastern component Bb, separated by
approximately $0\farcs070$.}} 
\label{fig:HIP_79431_Imaging_Cutout} 
\end{center}
\end{figure}

Here, we present the discovery of HIP~79431~Bab, a binary brown dwarf companion located at a projected separation of $\approx30$~AU from HIP~79431~A using JWST/MIRI coronagraphic and Keck/NIRC2 adaptive optics imaging (Figure~\ref{fig:HIP_79431_Imaging_Cutout}). This paper is organized as follows. Section~\ref{sec:observations} describes the JWST/MIRI, Keck/NIRC2, and VLT/NACO imaging. In  Section~\ref{sec:orbit_fits} we present the joint orbit fit of the HIP 79431 system. In Sections~\ref{sec:Results} and \ref{sec:Discussion} we  contextualize the results and discuss our interpretation in the framework of dynamics and orbital characterization. Finally, we summarize our conclusions in Section~\ref{sec:Conclusion}.

\newpage

\section{OBSERVATIONS AND IMAGING ANALYSIS}\label{sec:observations}

\subsection{JWST/MIRI Coronagraphic Imaging}\label{sec:MIRI_imaging}

We observed HIP~79431 with the Mid-Infrared Instrument \citep[MIRI;][]{wright2023} on JWST on UT 2026 August 28 as part of GO~9091 (PI: M.~Morgan). Coronagraphic images were obtained with the four-quadrant phase masks \citep[4QPMs;][]{rouan2000,boccaletti2015} in the F1065C and F1550C filters, using the MASK1065 and MASK1550 subarrays and the FASTR1 readout pattern. Each science exposure consisted of 12 integrations of 1251 groups (300.06~s per integration), for an effective exposure time of 3600.7~s per filter. We observed HD~148427, a nearby K-type star located $6.7^\circ$ from HIP~79431, as a reference for reference star differential imaging (RDI), using the same filters and coronagraphic masks with the 9-POINT-SMALL-GRID dither pattern \citep{Soummer2014,Lajoie2016}. The reference dither helps to improve PSF subtraction of the science images. Each reference dither position comprised 12 integrations of 295 (F1065C) or 303 (F1550C) groups, totaling 7660~s and 7867~s of reference data. We also acquired two-point blank-sky observations matched in readout settings to both the science and reference exposures to remove the thermal background and the ``glowstick'' stray-light feature of the MIRI coronagraphs \citep{boccaletti2022}. All eight observations---comprising the reference-star backgrounds, reference star, science target, and science-target backgrounds in both filters---were obtained in consecutive visits on UT 2026 August 28 between 04:36:28 and 18:11:48 (UTC), spanning a total of $\sim$13.6~hr to minimize wavefront variations between the science target and reference-star observations.

We reduced the data with \texttt{spaceKLIP} \citep{kammerer2022,carter2023}, which runs stages 1 and 2 of the \texttt{jwst} calibration pipeline \citep[v3.0.0, CRDS context \texttt{jwst\_1584.pmap};][]{bushouse2026} with modifications for coronagraphic data and preserves the individual integrations. We trimmed the four reference-pixel columns and a one-pixel border from each frame, flagged pixels with bad data-quality values (together with their neighbors) and $>5\sigma$ outliers relative to adjacent pixels, and replaced them by two-dimensional interpolation. The matched blank-sky exposures were then subtracted from the science and reference integrations, and all frames were aligned using the stellar positions in the calibrated headers. We modeled and removed the residual starlight with the Karhunen--Lo\`eve Image Projection algorithm \citep[KLIP;][]{soummer2012} as implemented in \texttt{pyKLIP} \citep{wang2015}, using only the 108 HD~148427 integrations as the reference library.  We computed reductions with 1, 2, 5, 10, and 20 KL modes over a single annulus and subsection, and adopted KL~=~5 as our nominal reduction.

\begin{figure*}
\begin{center}
{\includegraphics[width=\linewidth]{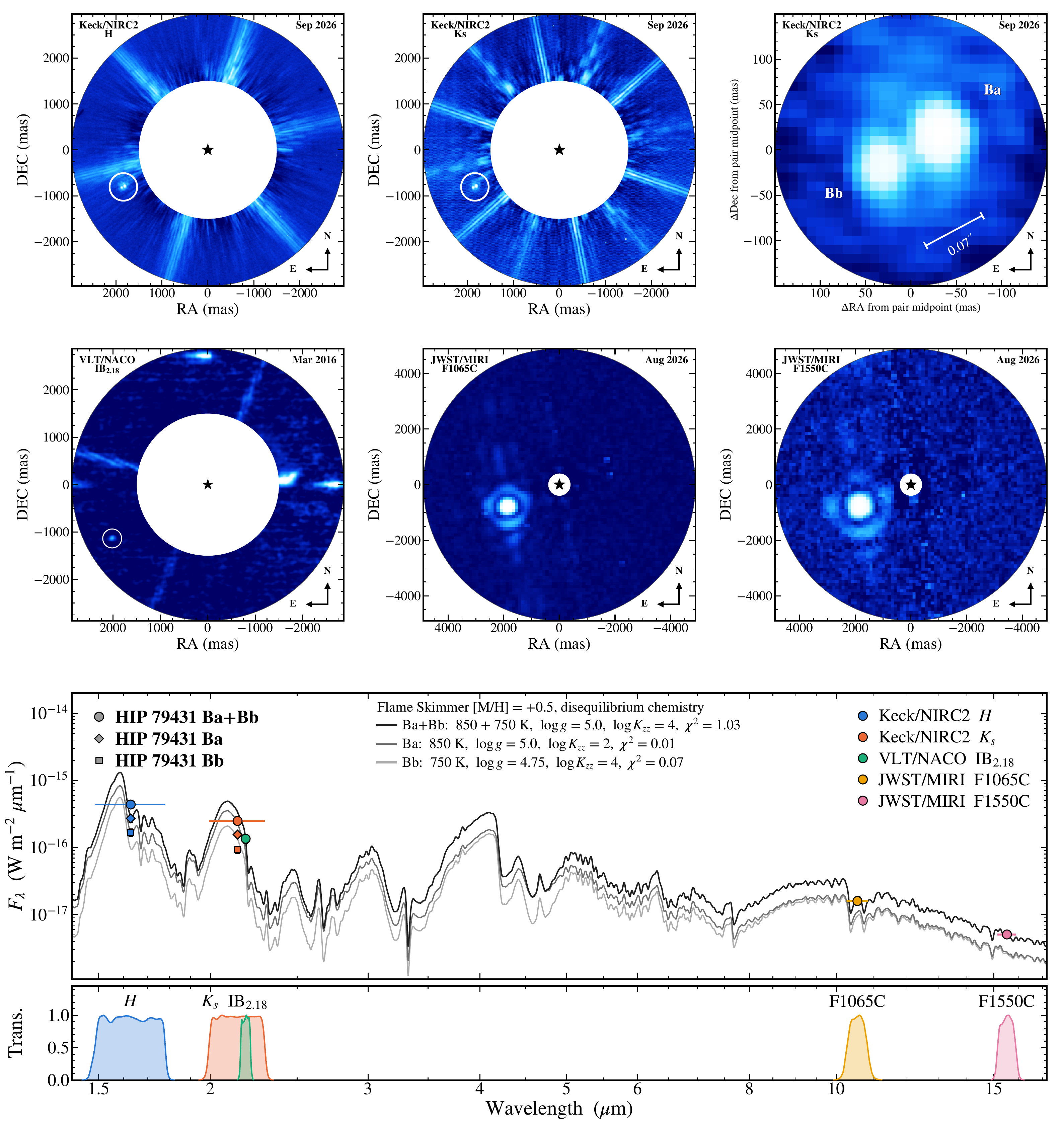}
\caption{JWST/MIRI, Keck/NIRC2, and VLT/NACO imaging of HIP~79431~Bab. \textbf{Top:} Keck/NIRC2 imaging in the $H$ and $K_s$ bands, with the inset (far right) resolving the companion into a tight brown-dwarf binary. \textbf{Middle:} New JWST/MIRI coronagraphic imaging in the F1065C and F1550C filters and archival VLT/NACO imaging in the IB~(2.18~$\mu$m) filter, in which the companion remains unresolved. North is up and east is left in all images. \textbf{Bottom:} Photometry of HIP~79431~Ba+Bb (circles) and of the resolved components Ba (diamonds) and Bb (squares) in $F_\lambda$, colored by instrument and filter, with horizontal bars marking the filter widths; the NACO and MIRI points are combined light only. Gray curves show the best-fitting cloud-free Sonora Flame Skimmer disequilibrium chemistry spectra \citep{mang2026} with [M/H]~$=+0.5$ and solar C/O, taken from the model grid and placed at the Gaia DR3 distance using the evolutionary radii of the models. Ba (medium gray) and Bb (light gray) are each fit to their resolved $H$ and $K_s$ photometry. Ba+Bb (black) is fit to the combined $H$, $K_s$, F1065C, and F1550C photometry as the sum of two coeval components with a common $\log g$ and $\log K_{zz}$. The NACO point is not used in the fits. Best-fit parameters are given in the legend, and the spectra are smoothed to $R\approx150$ for display.} 
\label{fig:HIP_79431_Imaging}}
\end{center}
\end{figure*}

The companion is detected in both filters at a separation of $\approx2\farcs0$ (Figure~\ref{fig:HIP_79431_Imaging}), with signal-to-noise ratios of $\approx$50 in F1065C and $\approx$35 in F1550C. We measured these by comparing the flux in a $\lambda/D$-diameter aperture at the source position with non-overlapping apertures at the same separation, applying the small-sample correction of \citet{mawet2014}. Because the $0\farcs070$ Ba--Bb pair lies well inside the MIRI diffraction limit ($\lambda/D\approx0\farcs34$ and $0\farcs49$), the MIRI source is unresolved and traces the combined light of both components. We measured its position and flux with the KLIP forward-modeling framework \citep[KLIP-FM;][]{pueyo2016} in \texttt{spaceKLIP}, using coronagraphic PSFs from \texttt{STPSF} \citep[formerly \texttt{WebbPSF};][]{perrin2014} generated with \texttt{webbpsf\_ext}\footnote{\url{https://github.com/JarronL/webbpsf_ext}} to include the position-dependent 4QPM transmission. The posteriors were sampled with \texttt{emcee} \citep{foremanmackey2013} using 32 walkers, 250 burn-in steps, and 600 production steps within a $21\times21$-pixel fitting box. Because the stellar positions behind the masks are taken from the pipeline headers rather than an independent target-acquisition calibration, we add 20~mas in quadrature to the astrometric uncertainties, two to four times the 5--10~mas 4QPM centering accuracy demonstrated on sky \citep{boccaletti2022,Dicken2024}. We likewise add 0.10~mag to the photometric uncertainties, well above the formal MIRI flux-calibration uncertainty \citep{Gordon2025}. The resulting combined-light flux densities are $595\pm55~\mu$Jy (F1065C) and $408\pm38~\mu$Jy (F1550C; Table~\ref{tab:hip79431_imaging_mags}), and they change by $\lesssim2\%$ across the full range of KL modes.

\subsection{Keck/NIRC2 Imaging}\label{sec:NIRC2_coronagraphy}
We obtained follow-up adaptive-optics imaging of HIP~79431 on UT 2026 September 2 with NIRC2 at the W.~M.~Keck Observatory, using the Keck~II natural-guide-star adaptive-optics system \citep{wizinowich2000} and the NIRC2 narrow camera. All data were taken in position angle mode, which keeps a fixed sky orientation on the detector, over airmass of 1.48--1.62. The $\approx$30-minute sequence began with 20 unsaturated $K_s$ ($\lambda_c=2.146~\mu$m; $\Delta\lambda=0.311~\mu$m) exposures of the primary in a $192\times248$-pixel subarray (0.018~s $\times$ 20 coadds each), followed by 14 unocculted full-frame $K_s$ images (2.70~s each; 37.8~s total) in which the stellar core was deliberately saturated to increase sensitivity to the faint companion. We then placed the star behind the partly transmissive 600-mas-diameter coronagraph and obtained five 10-s frames in $K_s$ and six in $H$, followed by 20 unsaturated $H$ ($\lambda_c=1.633~\mu$m; $\Delta\lambda=0.296~\mu$m)  exposures (0.015~s each) with the star displaced from the occulting spot. The short unsaturated exposures in each filter provide the empirical PSF templates and photometric reference for the primary.

Raw frames were dark subtracted using matched darks taken on UT 2026 September 3, flat fielded, and cleaned of bad pixels. Geometric distortions were corrected using the solution of \citet{serviceNewDistortionSolution_2016} for the narrow-field mode of NIRC2, with a plate scale of $9.971\pm0.005$~mas~pixel$^{-1}$ and a north-angle offset of $-0.262\degr\pm0.020\degr$. We located HIP~79431 in each coronagraphic frame from the centroid of the post-coronagraph stellar core, and in each saturated direct imaging frame by fitting the central flux deficit of the saturated core with an inverted Gaussian on a quadratic background. One $H$-band coronagraphic frame, whose stellar centering and PSF fit disagreed with the remainder of the sequence, was rejected, leaving 49.9~s of on-source integration in each coronagraphic filter.

The companion is resolved into two point sources separated by $\approx$1.6~$\lambda/D$ at $K_s$ in all three sequences (Figure~\ref{fig:HIP_79431_Imaging}). We designate the brighter, northwestern component Ba and the fainter, southeastern component Bb. In each frame, we fit the pair with two scaled copies of the host's PSF measured from the unsaturated frames in the same filter. This enables each copy  to have its own position and brightness. We implemented a small Gaussian smoothing shared by both copies to match the slightly broader PSF of the longer exposures (fitted kernel widths $\sigma\leq0.15$~pixel), and a tilted plane for the local background. We then fit the component offsets jointly across each sequence with \texttt{emcee} \citep{foremanmackey2013} using 32 walkers, 250 burn-in and 600 production steps. The astrometric uncertainties combine the larger of the posterior width and the frame-to-frame scatter with the plate-scale and north-angle uncertainties, a 1~mas residual-distortion term, and a 5~mas floor (\citealt{Bowler2018}) for locating the primary behind the coronagraph or within its saturated core. Tests with alternative PSF templates and fitting windows motivate additional uncertainties of 1~mas in separation and $0\fdg8$ in the position angle. In the $K_s$ data, Ba and Bb are separated by $70.5\pm1.8$~mas at a position angle of $118\fdg1\pm1\fdg4$, with a flux ratio of $F_{\rm Bb}/F_{\rm Ba}\approx0.60$ and $\Delta K_s({\rm Bb}-{\rm Ba})=0.55\pm0.10$~mag; the $H$ data give the same magnitude difference ($0.55\pm0.10$~mag). We adopt the non-coronagraphic $K_s$ sequence for $K_s$ photometry and use the coronagraphic $K_s$ frames only for astrometry and the Ba--Bb flux ratio, because their pupil configuration differs from that of the short calibration frames and yields a $\approx$0.24~mag offset in the flux calibration. Final relative astrometry and photometry are listed in Table~\ref{tab:hip79431_imaging_mags}.

\begin{floatrotatetable}
\rotate
\begin{deluxetable*}{llllccccccccc}
\setlength{\textwidth}{\textheight}
\setlength{\linewidth}{\textwidth}
\setlength{\columnwidth}{\textwidth}
\setlength{\hsize}{\textwidth}
\tabletypesize{\fontsize{9}{11}\selectfont}
\tablewidth{\textwidth}
\setlength{\tabcolsep}{3pt}
\tablecaption{Imaging observations, relative astrometry, and photometry
of HIP 79431 A, Ba, and Bb\label{tab:hip79431_imaging_mags}.}
\tablehead{
\colhead{UT date} &
\colhead{Instrument} &
\colhead{Filter} &
\colhead{Source} &
\colhead{$t_{\mathrm{int}}$\tablenotemark{a}} &
\colhead{$\rho$} &
\colhead{$\sigma_{\rho}$} &
\colhead{$\theta$} &
\colhead{$\sigma_{\theta}$} &
\colhead{$\Delta m$} &
\colhead{$\sigma_{\Delta m}$} &
\colhead{$m$\tablenotemark{b}} &
\colhead{$\sigma_m$} \\
\colhead{} &
\colhead{} &
\colhead{} &
\colhead{} &
\colhead{(s)} &
\colhead{($^{\prime\prime}$)} &
\colhead{($^{\prime\prime}$)} &
\colhead{($^\circ$)} &
\colhead{($^\circ$)} &
\colhead{(mag)} &
\colhead{(mag)} &
\colhead{(mag)} &
\colhead{(mag)}
}
\startdata
\multicolumn{13}{c}{Unresolved Ba+Bb relative to A} \\[3pt]
\hline
2016-03-16 & VLT/NACO & $\mathrm{IB}_{2.18}$ & Ba+Bb & 189.00 & $2.317$ & $0.013$ & $119.70$ & $0.43$ & $9.65$ & $0.15$ & $16.15$ & $0.16$ \\
2026-08-28 & JWST/MIRI & F1065C\tablenotemark{c} & Ba+Bb & 3600.71 & $2.024$ & $0.020$ & $113.61$ & $0.57$ & $5.58$ & $0.11$ & $11.89$ & $0.10$ \\
2026-08-28 & JWST/MIRI & F1550C\tablenotemark{c} & Ba+Bb & 3600.71 & $2.011$ & $0.020$ & $113.69$ & $0.57$ & $5.20$ & $0.11$ & $11.48$ & $0.10$ \\
\hline
\multicolumn{13}{c}{Resolved Ba and Bb relative to A} \\[3pt]
\hline
2026-09-02 & Keck/NIRC2 & $K_s$ & Ba & 37.76 & $1.973$ & $0.005$ & $113.54$ & $0.16$ & $9.53$ & $0.10$ & $16.11$ & $0.11$ \\
2026-09-02 & Keck/NIRC2 & $K_s$ & Bb & 37.76 & $2.043$ & $0.005$ & $113.70$ & $0.15$ & $10.09$ & $0.13$ & $16.67$ & $0.13$ \\
2026-09-02 & Keck/NIRC2 & $K_s$ & Midpoint\tablenotemark{d} & 37.76 & $2.008$ & $0.005$ & $113.62$ & $0.16$ & $\cdots$ & $\cdots$ & $\cdots$ & $\cdots$ \\
2026-09-02 & Keck/NIRC2 & $K_s$+corona600\tablenotemark{e} & Ba & 49.89 & $1.974$ & $0.005$ & $113.79$ & $0.15$ & $\cdots$ & $\cdots$ & $\cdots$ & $\cdots$ \\
2026-09-02 & Keck/NIRC2 & $K_s$+corona600\tablenotemark{e} & Bb & 49.89 & $2.045$ & $0.005$ & $113.91$ & $0.15$ & $\cdots$ & $\cdots$ & $\cdots$ & $\cdots$ \\
2026-09-02 & Keck/NIRC2 & $H$+corona600\tablenotemark{e} & Ba & 49.89 & $1.972$ & $0.005$ & $113.60$ & $0.16$ & $9.72$ & $0.12$ & $16.58$ & $0.13$ \\
2026-09-02 & Keck/NIRC2 & $H$+corona600\tablenotemark{e} & Bb & 49.89 & $2.041$ & $0.005$ & $113.72$ & $0.15$ & $10.24$ & $0.13$ & $17.10$ & $0.14$ \\
\hline
\multicolumn{13}{c}{Bb relative to Ba ($\Delta m=m_{\rm Bb}-m_{\rm Ba}$)} \\[3pt]
\hline
2026-09-02 & Keck/NIRC2 & $K_s$ & Bb$-$Ba & 37.76 & $0.0705$ & $0.0017$ & $118.09$ & $1.42$ & $0.55$ & $0.10$ & $\cdots$ & $\cdots$ \\
2026-09-02 & Keck/NIRC2 & $K_s$+corona600\tablenotemark{e} & Bb$-$Ba & 49.89 & $0.0708$ & $0.0017$ & $117.24$ & $1.42$ & $0.49$ & $0.10$ & $\cdots$ & $\cdots$ \\
2026-09-02 & Keck/NIRC2 & $H$+corona600\tablenotemark{e} & Bb$-$Ba & 49.89 & $0.0694$ & $0.0018$ & $117.03$ & $1.44$ & $0.55$ & $0.10$ & $\cdots$ & $\cdots$ \\
\enddata
\tablenotetext{a}{\fontsize{7.5}{9}\selectfont
Total retained on-source integration time. Repeated values refer to the same frames.}
\tablenotetext{b}{\fontsize{7.5}{9}\selectfont
NACO and NIRC2 companion magnitudes are $m_{\rm A}+\Delta m$, using synthetic host magnitudes of $6.50\pm0.04$ (NACO $\mathrm{IB}_{2.18}$), $6.57\pm0.04$ (NIRC2 $K_s$), and $6.86\pm0.05$~mag (NIRC2 $H$) from PHOENIX/BT-Settl spectra \citep{allard2012} normalized to 2MASS and AllWISE photometry \citep{skrutskie2006,cutri2013} and integrated through the Keck/NIRC2 and VLT/NACO filter profiles from the SVO Filter Profile Service \citep{Rodrigo2012,Rodrigo2020,Rodrigo2024} on the CALSPEC Vega system \citep{bohlin2020}. MIRI magnitudes use zero points of 33.89 and 15.95~Jy in F1065C and F1550C, and their $\Delta m$ are relative to synthetic host magnitudes of $6.31\pm0.04$ and $6.28\pm0.04$~mag.}
\tablenotetext{c}{\fontsize{7.5}{9}\selectfont
Four-quadrant phase-mask (4QPM) coronagraph.}
\tablenotetext{d}{\fontsize{7.5}{9}\selectfont
Geometric midpoint of Ba and Bb in the direct $K_s$ images, used as the 2026 NIRC2 relative astrometry in the orbit fit (Section~\ref{sec:orbit_fits}).}
\tablenotetext{e}{\fontsize{7.5}{9}\selectfont
600-mas-diameter focal-plane coronagraph (corona600). Contrasts relative to A are not reported for the coronagraphic $K_s$ frames because their pupil configuration differs from that of the unocculted calibration frames (Section~\ref{sec:NIRC2_coronagraphy}); the internal flux ratio is unaffected. The $H$ photometry assumes no throughput difference between the two configurations, which we did not measure.}
\end{deluxetable*}
\end{floatrotatetable}

\begin{figure*}
\centering
\includegraphics[width=\linewidth]{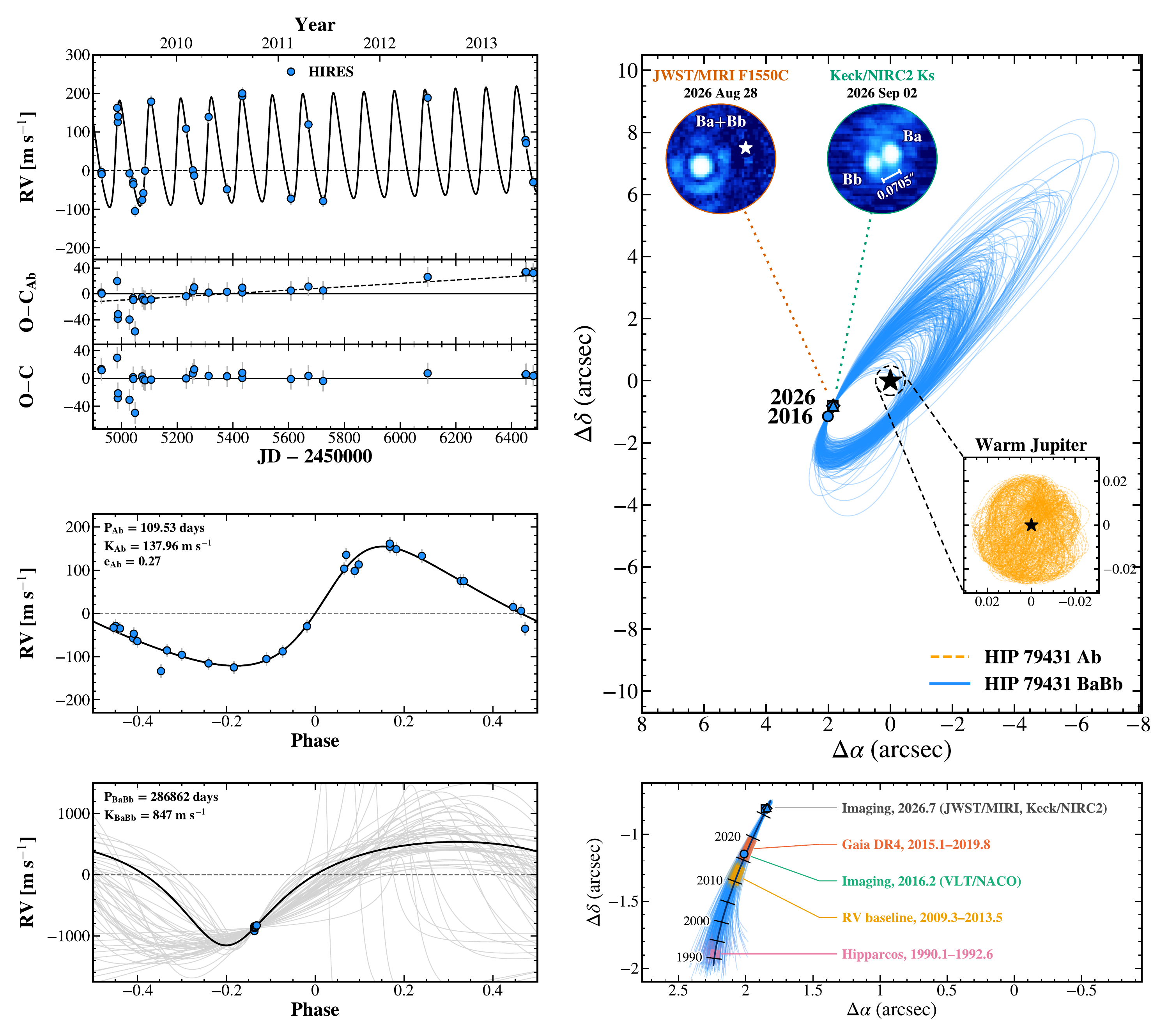}
\caption{\textbf{Left:} Keck/HIRES RVs of HIP~79431, with the highest-posterior joint \texttt{Octofitter} model (black). Below are the residuals after subtracting only the warm Jupiter (O$-$C$_{\rm b}$; dashed line shows the Ba+Bb signal) and after subtracting both the signal of the warm Jupiter and the acceleration (O$-$C). The bottom two panels show the RVs phase-folded on the orbits of Ab and Ba+Bb, with 50 random posterior draws of the Ba+Bb orbit in gray. \textbf{Right:} Sky-projected orbits of Ba+Bb relative to HIP~79431~A for 240 posterior draws, with the 2016 VLT/NACO and 2026 JWST/MIRI and Keck/NIRC2 astrometry and the MIRI F1550C and NIRC2 $K_s$ images. The inset shows the much smaller orbit of the warm Jupiter. The lower panel zooms in on the observed arc of Ba+Bb from 1988 to 2026 for the same posterior draws with colored segments marking where Ba+Bb lay during the Hipparcos (1990.1--1992.6), Keck/HIRES (2009.3--2013.5), Gaia DR4 (2015.1--2019.8) observations, and the 2016.2 (VLT/NACO) and 2026.7 (JWST/MIRI and Keck/NIRC2) imaging epochs.}
\label{fig:HIP_79431_RV_Orbit_Fit}
\end{figure*}

\subsection{VLT/NACO Imaging}\label{sec:NACO_Imaging}
To extend the astrometric baseline, we retrieved archival imaging of HIP~79431 obtained with NAOS--CONICA \citep[NACO;][]{lenzen2003,rousset2003} at the VLT on UT 2016 March 16 (ESO program 096.D-0818(A), PI: K. Ward-Duong). The data were taken with the S13 camera and the IB\_2.18 intermediate-band filter ($\lambda_c\approx2.18~\micron$, $\Delta\lambda\approx0.06~\micron$) in jittered cube mode. The science sequence comprises six dithered cubes of six 5.25-s frames (189~s in total), preceded by two cubes of forty 0.5-s frames in which the primary is unsaturated; these provide the stellar PSF and photometric reference. The field was rotated by less than $1\degr$, so we treated the data as dithered direct imaging.

Using same-setup calibrations from the ESO archive, we subtracted dark frames that intentionally matched the integration time, divided by a lamp-on minus lamp-off flat, and masked bad pixels. The sky was estimated from the median of the six dither positions and subtracted. We then registered the 36 science frames on the fitted position of the primary, combined them with a sigma-clipped mean, and subtracted an azimuthal-median model of the stellar halo. Because the core of the primary is nonlinear in the 5.25-s frames, all photometry is referenced to the short exposures.

The companion is detected at $2\farcs32$ with a signal-to-noise ratio of 9.4, measured by cross-correlating the image with the unsaturated stellar PSF and normalizing by the noise at the same separation (e.g., \citealt{Ruffio2017}), and is recovered independently in each half of the sequence (S/N~=~7.7 and 8.1). At the angular resolution of these data ($\lambda/D\approx55$~mas), the Ba--Bb pair is unresolved, so we treat the measurement as the photocenter of the system. We measure its position and flux by fitting the short-exposure PSF and estimate uncertainties from bootstrap resampling of the six dithers and from 45 equal-brightness injections at empty locations. We adopt a plate scale of $13.26\pm0.06$~mas~pixel$^{-1}$ and a true-north correction of $+0\fdg34\pm0\fdg38$, whose uncertainties are comparable to the spread of published S13 calibrations \citep{Ginski2014,Vogt2015}. We also add 7~mas in quadrature for uncorrected distortion, the largest offset measured for the S13 camera \citep{Plewa2018}. This yields a separation of $2316.6\pm13.0$~mas, a position angle of $119\fdg70\pm0\fdg43$, and a contrast of $\Delta{\rm IB}_{2.18}=9.65\pm0.15$~mag. This corresponds to an apparent magnitude of $16.15\pm0.16$~mag, adopting a synthetic primary magnitude of $6.50\pm0.04$~mag obtained by integrating a BT-Settl model spectrum of A, scaled to its 2MASS and AllWISE photometry, through the IB\_2.18 filter profile (see Table~\ref{tab:hip79431_imaging_mags}).

\begin{deluxetable*}{lccc}
\setlength{\tabcolsep}{3pt}
\tabletypesize{\scriptsize}
\tablewidth{0pt}
\tablecolumns{4}
\tablecaption{HIP 79431: marginal MAP estimates and highest-density intervals for the orbits of Ba+Bb and Ab\label{tab:hip79431_system_orbital_params}}
\tablehead{\colhead{Parameter} & \colhead{MAP\tablenotemark{a}} & \colhead{95.45\% HDI} & \colhead{Prior}}
\startdata
\hline
\multicolumn{4}{c}{Fitted Parameters: Outer Orbit (Ba+Bb)} \\
\hline
$M_{\star}$ ($M_\odot$) & $0.466^{+0.011}_{-0.011}$ & $[0.446,\,0.492]$ & $\mathcal{N}(0.470,\,0.010)$ \\
$M_{\mathrm{Ba+Bb}}$ ($M_{\mathrm{Jup}}$) & $178^{+67}_{-68}$ & $[67,\,332]$ & $\mathcal{N}(100,\,90)$, $1<M<500$ \\
$a$ (au) & $47^{+14}_{-12}$ & $[25,\,92]$ & log-uniform, $1<a<1000$ \\
$i$ ($^\circ$) & $106.5^{+3.2}_{-2.9}$ & $[100.3,\,117.4]$ & $\sin i$, $0<i<180^\circ$ \\
$e$ & $0.18^{+0.12}_{-0.17}$ & $[0.00,\,0.62]$ & $\mathcal{U}(0,\,1)$ \\
$\omega$ ($^\circ$)\tablenotemark{b} & $330^{+44}_{-112}$ & $[154,\,435]$ & $\mathcal{U}(0,\,360^\circ)$ \\
$\Omega$ ($^\circ$)\tablenotemark{b} & $139.6^{+4.7}_{-4.5}$ & $[129.6,\,153.3]$ & $\mathcal{U}(0,\,360^\circ)$ \\
$M_{0}$ ($^\circ$)\tablenotemark{b,c} & $42^{+141}_{-42}$ & $[-52,\,263]$ & $\mathcal{U}(0,\,360^\circ)$ \\
Parallax (mas) & $68.585^{+0.028}_{-0.029}$ & $[68.525,\,68.642]$ & $\mathcal{U}(50,\,90)$ \\
\hline
\multicolumn{4}{c}{Derived Parameters: Ba+Bb} \\
\hline
$P$ (yr) & $400^{+160}_{-140}$ & $[130,\,1050]$ & \nodata \\
$T_{\mathrm{p}}$ (BJD$-2450000$)\tablenotemark{d} & $-47000^{+39000}_{-14000}$ & $[-91000,\,5000]$ & \nodata \\
$q_{\mathrm{out}}=M_{\mathrm{Ba+Bb}}/M_\star$ & $0.36^{+0.15}_{-0.13}$ & $[0.13,\,0.68]$ & \nodata \\
\hline
\multicolumn{4}{c}{Fitted Parameters: Inner Orbit (Ab)} \\
\hline
$M_{\mathrm{Ab}}$ ($M_{\mathrm{Jup}}$)\tablenotemark{e} & $1.95^{+0.26}_{-0.16}$ & $[1.68,\,2.83]$ & log-uniform, $0.3<M_{\mathrm{Ab}}<13$ \\
$a_{\mathrm{Ab}}$ (au) & $0.3478^{+0.0028}_{-0.0027}$ & $[0.3427,\,0.3545]$ & log-uniform, $0.05<a_{\mathrm{Ab}}<1.5$ \\
$i_{\mathrm{Ab}}$ ($^\circ$) & $91^{+19}_{-36}$ & $[36,\,129]$ & $\sin i$, $0<i<180^\circ$ \\
$e_{\mathrm{Ab}}$ & $0.269^{+0.037}_{-0.040}$ & $[0.186,\,0.345]$ & $\mathcal{U}(0,\,0.95)$ \\
$\omega_{\mathrm{Ab}}$ ($^\circ$)\tablenotemark{b} & $112.3^{+9.2}_{-9.0}$ & $[93.1,\,131.0]$ & $\mathcal{U}(0,\,360^\circ)$ \\
$\Omega_{\mathrm{Ab}}$ ($^\circ$)\tablenotemark{b} & $172^{+46}_{-56}$ & $[71,\,252]$ & $\mathcal{U}(0,\,360^\circ)$ \\
$M_{0,\mathrm{Ab}}$ ($^\circ$)\tablenotemark{c} & $60.8^{+8.6}_{-7.5}$ & $[44.7,\,78.3]$ & $\mathcal{U}(0,\,360^\circ)$ \\
\hline
\multicolumn{4}{c}{Derived Parameters: Ab} \\
\hline
$P_{\mathrm{Ab}}$ (day) & $109.56^{+0.24}_{-0.28}$ & $[109.01,\,110.04]$ & \nodata \\
$T_{\mathrm{p,Ab}}$ (BJD$-2450000$) & $5091.5^{+2.3}_{-2.6}$ & $[5086.1,\,5096.4]$ & \nodata \\
$q_{\mathrm{Ab}}=M_{\mathrm{Ab}}/M_\star$ & $0.00397^{+0.00052}_{-0.00032}$ & $[0.00343,\,0.00577]$ & \nodata \\
$M_{\mathrm{Ab}}\sin i_{\mathrm{Ab}}$ ($M_{\mathrm{Jup}}$) & $1.885^{+0.084}_{-0.080}$ & $[1.719,\,2.058]$ & \nodata \\
$K_{\mathrm{Ab}}$ ($\mathrm{m\,s^{-1}}$) & $137.9^{+5.4}_{-5.5}$ & $[126.4,\,149.1]$ & \nodata \\
\enddata
\tablenotetext{a}{Marginal maximum a posteriori (MAP) value with the bounds of the 68.3\% highest-density interval (HDI) that contains it.}
\tablenotetext{b}{Angles follow the \texttt{Octofitter} convention, in which $\omega$ is the argument of periastron of the companion's orbit (the stellar value is $\omega+180^\circ$). Intervals that cross $0^\circ$ are written continuously, with bounds below $0^\circ$ or above $360^\circ$.}
\tablenotetext{c}{Mean anomaly at the reference epoch MJD~55000 (2009 June 18).}
\tablenotetext{d}{Last periastron passage before 2010.0.}
\tablenotetext{e}{The astrometric reflex motion only weakly constrains the $\sim$100-day orbit, so $M_{\mathrm{Ab}}$ is prior dependent; the Gaia DR4 astrometry exclude near face-on orbits, giving $M_{\mathrm{Ab}}<2.8~M_{\mathrm{Jup}}$ (95\%).}
\tablecomments{$\mathcal{U}(a,b)$ is uniform between $a$ and $b$. $\mathcal{N}(\mu, \sigma)$ is a Gaussian with mean $\mu$ and standard deviation $\sigma$, truncated where bounds are given; the Ba+Bb mass prior is in $M_{\mathrm{Jup}}$. Angles are sampled as unit vectors, giving uniform priors on the circle. Posterior from the final round of three independent \texttt{Octofitter} runs (196,608 draws).}
\end{deluxetable*}

\section{Orbit Fits}\label{sec:orbit_fits}
We jointly model the Keplerian orbits of the warm Jupiter HIP~79431~Ab and the Ba+Bb brown-dwarf binary (treated as one source here) using the orbit-fitting package \texttt{Octofitter} \citep{Thompson2023}. The fit (shown in Figure~\ref{fig:HIP_79431_RV_Orbit_Fit}) combines 27 Keck/HIRES RVs obtained between 2009 and 2013 \citep{Butler2017}, relative astrometry of Ba+Bb spanning a decade (VLT/NACO in 2016; JWST/MIRI F1065C and F1550C and Keck/NIRC2 $K_s$ in 2026; Table~\ref{tab:hip79431_imaging_mags}), the Gaia DR4 epoch astrometry of HIP~79431~A \citep{GaiaMission2016,GaiaDR4_2026,Hernandez2026}, and the Hipparcos position of A calibrated to the Gaia DR4 reference frame \citep{ThompsonBlakely2026HipTyc}. For Gaia DR4, we fit the 414 along-scan CCD measurements from 47 field-of-view transits (2015--2020) directly with \texttt{Octofitter}'s Gaia DR4 epoch model, sampling the position, proper motion, and parallax of A at the DR4 reference epoch (J2017.5) jointly with the orbits under broad priors. The measurement covariance adds a white per-CCD jitter and a jitter term shared by all CCDs within a transit.  We  also included a linear term in the tabulated along-scan color factor with a free coefficient. For Hipparcos \citep{vanLeeuwen2007}, we used only the calibrated catalog position at its central epoch (J1991.24), placed in the Gaia DR4 frame with uncertainties calibrated against Gaia DR4. Positions, proper motions, and RVs are propagated in three dimensions within a common barycentric frame, so the secular ``perspective'' acceleration is modeled. We also placed a Gaussian prior on the radial velocity from Gaia DR3 ($-4.93\pm0.19$~km~s$^{-1}$) and fit the HIRES RVs with a free zero point and jitter. Ba+Bb orbits the barycenter of A and Ab, and both companions are treated as dark (contributing negligible flux) in the Hipparcos and Gaia bands, so the astrometric photocenter is that of the host star.

The NACO and MIRI positions trace the photocenter of the unresolved pair, and the NIRC2 position is the geometric midpoint of the resolved components. We apply no correction to the center of mass: for the measured flux ratio and the similar photometric masses of Ba and Bb, these offsets are expected to be $\lesssim$10~mas for the photocenters, below the NACO and MIRI uncertainties of 13--20~mas, and $\approx$2~mas for the NIRC2 midpoint. The two MIRI bands are treated as independent measurements.

We adopt Gaussian priors on the primary mass ($M_{\rm A}$), the Gaia DR3 parallax, and the combined mass of Ba+Bb ($M_{\rm Ba+Bb}$).\footnote{We adopted a broad Gaussian prior on the combined mass of Ba+Bb, centered at 100~$M_{\rm Jup}$ (just above the hydrogen-burning limit) with $\sigma=90~M_{\rm Jup}$, truncated to 1--500~$M_{\rm Jup}$. We also run three independent fits with a log-uniform prior on the combined mass of Ba+Bb and find a less constrained dynamical mass of $M_{\rm Ba+Bb}=215^{+136}_{-113}~M_{\rm Jup}$.} A log-uniform prior is used on the mass of the warm Jupiter ($M_{\rm Ab}$). For both companions we adopted log-uniform priors on the semimajor axes ($a$), uniform priors on the eccentricities ($e$), isotropic $\sin i$ prior for the inclination ($i$), and uniform priors on the argument of periastron ($\omega$), the longitude of the ascending node ($\Omega$), and the mean anomaly at the reference epoch MJD~55000. The HIRES offset and jitter have a Gaussian prior ($0\pm1000$~m~s$^{-1}$) and a log-uniform prior (0.01--1000~m~s$^{-1}$), respectively, and the Gaia DR4 noise model includes free per-CCD and per-transit jitter terms. All prior bounds are listed in Table~\ref{tab:hip79431_system_orbital_params}. 
We sampled the posterior with non-reversible parallel tempering \citep{Syed2022} as implemented in \texttt{Pigeons.jl} \citep{Surjanovic2025}, using 32 tempered chains with a slice-sampler explorer for 16 adaptive rounds. We ran three independently seeded fits and adopted the final-round samples of each ($2^{16} = 65{,}536$ per run; 196,608 in total) with equal weight, without thinning or further burn-in removal. The three runs converge to the same posterior: for every sampled parameter, the rank-normalized split $\hat{R}$ \citep{Gelman1992,Vehtari2021}, which compares the scatter between and within runs and approaches 1 at convergence, is at most 1.02, and the bulk and tail effective sample sizes are at least 316 and 354. We summarize each parameter by its marginal maximum a posteriori (MAP) value and the 68.3\% highest-density interval (HDI) that contains it, and we quote these values throughout the paper (Table~\ref{tab:hip79431_system_orbital_params}). The joint posterior distributions are shown in Appendix~\ref{sec:Orbit_Fit_PARAMETERS}.

\begin{figure}
\begin{center}
{\includegraphics[width=\linewidth]{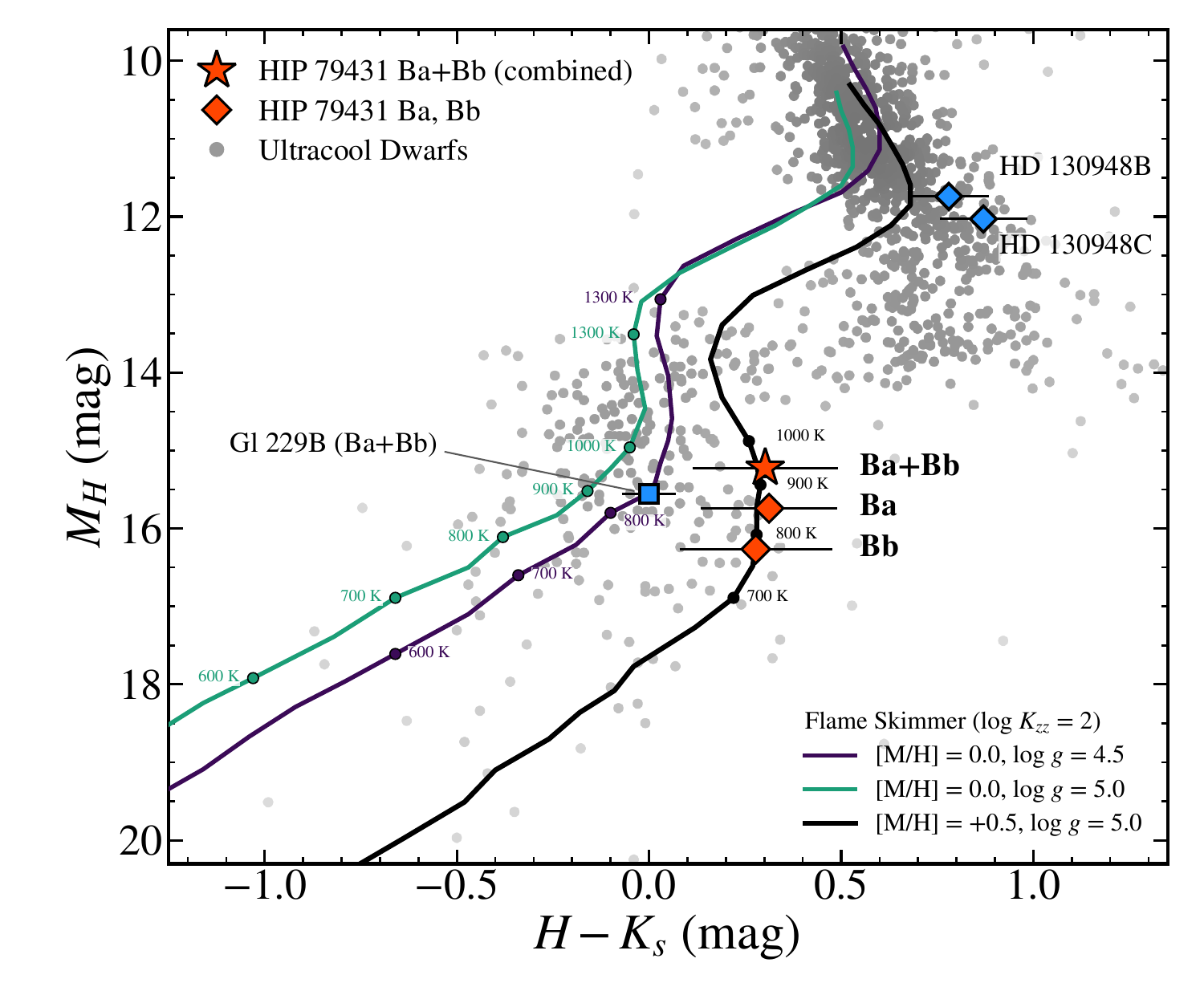}
\caption{Color--magnitude diagram ($H-K_s$ versus $M_H$) for HIP~79431~Ba and Bb. The red-orange star shows the combined light of Ba+Bb and the red-orange diamonds show the resolved components. They were measured in the Keck/NIRC2 $H$ and $K_s$ filters, converted to MKO $K$ and $H$ with synthetic color terms from the Flame Skimmer grid ($\Delta K=+0.14$~mag, $\Delta H=-0.02$~mag, with the scatter added to the uncertainties), and placed at the Gaia DR3 distance. Gray points are ultracool dwarfs and resolved binary components from the UltracoolSheet \citep{best_ultracoolsheet} with MKO $H$ and $K$ photometry, parallax ${\rm S/N}>3$, and color uncertainties below 0.3~mag. Blue diamonds mark the resolved L-dwarf binary HD~130948B and C \citep{Dupuy2009}, and the blue square marks the combined light of the T-dwarf binary Gliese~229Ba+Bb \citep{leggett2002,Xuan2024}. Lines show cloud-free Sonora Flame Skimmer tracks with disequilibrium chemistry ($\log K_{\rm zz}=2$) \citep{mang2026}, computed in the MKO $K$ and $H$ filters with solar C/O (0.458): [M/H]~$=0.0$ with $\log g=4.5$ (purple) and $\log g=5.0$ (teal), and [M/H]~$=+0.5$ with $\log g=5.0$ (black). Dots mark $T_{\rm eff}$ along each track.}
\label{fig:Ks_H_CMD}}
\end{center}
\end{figure}

\section{Results}\label{sec:Results}
\subsection{Orbital Parameters}
The joint orbit fit yields a semimajor axis of $a_{\rm B}=47^{+14}_{-12}$~au for the outer brown-dwarf pair, compared with its current projected separation of $\approx$30~au, and yields a combined dynamical mass of $M_{\rm Ba+Bb}=178^{+67}_{-68}~M_{\rm Jup}$. The orbit is well constrained in inclination ($i_{\rm B}=107^{+3}_{-3}$~deg) and longitude of the ascending node ($\Omega_{\rm B}=140^{+5}_{-5}$~deg), but its eccentricity and dynamical mass are only weakly constrained because the relative astrometry covers a small fraction of the orbit and the RVs span only 4~years. For the inner warm Jupiter, the fit gives a minimum mass of $M_{\rm Ab}\sin i=1.89^{+0.08}_{-0.08}~M_{\rm Jup}$, an orbital period of $109.56^{+0.24}_{-0.28}$~d, and an eccentricity of $e_{\rm Ab}=0.269^{+0.037}_{-0.040}$, while the new Gaia DR4 astrometry of the $\sim$100~day reflex motion excludes near face-on orbits, restricting the inclination of Ab to $39^\circ$--$127^\circ$ (95\%) and its true mass to $M_{\rm Ab}<2.8~M_{\rm Jup}$. All of these parameters are summarized in Table \ref{tab:hip79431_system_orbital_params}.

\citet{Morgan2025} independently modeled the HIRES RVs with \texttt{RadVel} \citep{Fulton2018}, fitting a Keplerian orbit for the warm Jupiter and a linear trend of $\dot{\gamma}=13.67^{+0.89}_{-0.91}$\,m\,s$^{-1}$\,yr$^{-1}$, which pointed to the then-unimaged outer companion. Their RV-only solution gives $e_{\mathrm{Ab}}=0.270^{+0.006}_{-0.006}$, $M_{\mathrm{Ab}}\sin i=1.96^{+0.01}_{-0.01}\,M_{\mathrm{Jup}}$, and $P_{\mathrm{Ab}}=109.41^{+0.06}_{-0.06}$~d, all within $\sim0.9\sigma$ of our joint \texttt{Octofitter} values. Over the same baseline, our fitted orbit of Ba+Bb implies an acceleration of $\dot{\gamma}=9.6^{+1.5}_{-2.6}$\,m\,s$^{-1}$\,yr$^{-1}$, consistent with the \texttt{RadVel} trend at the $\sim2.3\sigma$ level.

\subsection{Age Estimate}
HIP~79431 was observed during K2 Campaign~2 \citep{Howell2014}. A Lomb--Scargle periodogram \citep{Lomb1976,Scargle1982} of the K2SFF light curve \citep{VanderburgJohnson2014} shows a modulation at $40.6\pm0.4$~d, which we interpret as stellar rotation. The 77-day light curve covers fewer than two cycles, and the 24-day TESS Sector~91 light curve \citep{Ricker2015} is too short to confirm the rotation, therefore we treat this period as tentative. \citet{Doyle2018} find a rotation period of $\sim$42~d using the K2 photometry. For a $41$~d period, the M-dwarf rotation--age relation from \citet{EngleGuinan2023} gives an age of $\approx$3~Gyr. In addition, we propagate uncertainties in the rotation period, effective temperature, and metallicity through Monte Carlo sampling using the gyrochronology framework of \citet{Gaidos2023}. This calculation yields a  median ages of 2--6~Gyr, depending on the adopted effective temperature and metallicity, with 68\% credible intervals spanning $\approx$0.5--8~Gyr. Given these uncertainties, we adopt a typical field age of 5~Gyr for the remainder of this study.

\subsection{Mass and Temperature Estimate}
The available photometry and preliminary atmospheric modeling are consistent with a pair of mid-to-late T dwarfs. From the $K_s$ photometry, Ba and Bb have absolute magnitudes of $M_{K_s}=15.29\pm0.11$ and $15.85\pm0.13$~mag. This is well below the L-dwarf sequence and comparable to field T dwarfs \citep{DupuyLiu2012}, although their $H-K_s$ colors are redder than those of field T dwarfs of similar $M_H$ (Figure~\ref{fig:Ks_H_CMD}). Interpolating the resolved $K_s$ photometry onto the chemical-equilibrium ATMO 2020 evolutionary models \citep{Phillips2020}, computed in the NIRC2 $K_s$ passband for an assumed age of 5~Gyr, gives masses of $58.6^{+1.0}_{-0.9}~M_{\rm Jup}$ for Ba, the brighter northwestern component, and $53.1^{+1.2}_{-1.1}~M_{\rm Jup}$ for Bb, the fainter southeastern component, and effective temperatures of $\approx$1030 and $\approx$930~K for Ba and Bb, respectively. At an age of 0.5~Gyr, the same models give masses of $\approx$20 and $\approx$18~$M_{\rm Jup}$ and effective temperatures of $\approx$900 and $\approx$820~K for Ba and Bb, while at 8~Gyr they give $\approx$66 and $\approx$61~$M_{\rm Jup}$ and $\approx$1050 and $\approx$950~K. The uncertainties propagate the photometric and distance errors but exclude uncertainties in age and in the evolutionary models. 

The Sonora Flame Skimmer (\citealt{mang2026}) models with [M/H]~$=+0.5$ and $\log K_{\rm zz}=2$, whose track passes through the $H-K_s$ colors and $H$-band absolute magnitudes of both components as seen in Figure~\ref{fig:Ks_H_CMD}, instead give $T_{\rm eff}\approx900$ and $\approx$800~K and masses of $50.3\pm1.0$ and $45.1\pm1.2~M_{\rm Jup}$ at 5~Gyr, about 130~K ($\approx$13\%) cooler and $\approx$8~$M_{\rm Jup}$ less massive than the values inferred from ATMO 2020. At an age of 0.5~Gyr, these models give masses of $\approx$17 and $\approx$15~$M_{\rm Jup}$ and effective temperatures of $\approx$800 and $\approx$730~K for Ba and Bb, while at 8~Gyr they give $\approx$58 and $\approx$54~$M_{\rm Jup}$ and $\approx$920 and $\approx$820~K. The temperatures are therefore model dependent. ATMO 2020 assumes solar metallicity and chemical equilibrium at a fixed age of 5~Gyr, which implies $\log g\approx5.3$ for these masses. The Flame Skimmer models are metal rich and include disequilibrium chemistry but imply a similar $\log g\approx5.2$--5.3 at this age, so the difference arises mainly from metallicity: solar-metallicity Flame Skimmer models give $\approx$1000 and $\approx$905~K, close to ATMO. Neither estimate is based on a measured bolometric luminosity, so we consider the component temperatures uncertain at the $\approx$150~K level until resolved spectra are available.

We also estimate the properties of the binary components using the empirical relations of \citet{Sanghi2023}. Converting the NIRC2 $K_s$ photometry to the MKO system (synthetic $K_{\rm MKO}-K_{s,\rm NIRC2}\approx0.15$~mag) and adopting the Gaia DR3 parallax gives $M_{K,\rm MKO}=15.43\pm0.11$ and $16.00\pm0.13$~mag and $\log(L_{\rm bol}/L_\odot)=-5.24\pm0.07$ and $-5.37\pm0.07$, and the 5~Gyr radii then give $T_{\rm eff}=970\pm40$ and $900\pm40$~K and masses of $\approx$53 and $\approx$49~$M_{\rm Jup}$ (\citealt{Saumon2008}). The corresponding spectral types are $\approx$T6.5 and $\approx$T7, and the temperatures agree with ATMO 2020 to within 1.4$\sigma$, whereas the Flame Skimmer values are 1.8--2.4$\sigma$ cooler. At 0.5 or 8~Gyr, the temperatures become $\approx$860 and $\approx$800~K or $\approx$990 and $\approx$920~K and the masses $\approx$18 and $\approx$16 or $\approx$62 and $\approx$59~$M_{\rm Jup}$, while the luminosities and spectral types are unchanged.

These temperatures are cooler than the L/T transition and correspond to mid-to-late T spectral types in empirical temperature--spectral type relations \citep{Filippazzo2015,Kirkpatrick2021}. Because brown dwarfs cool and fade with time, an older assumed age would imply higher masses at the same observed magnitudes, while a younger age would imply lower masses. Resolved spectroscopy is needed to establish the spectral types of the two components, and continued astrometric monitoring of the pair will yield individual dynamical masses to test these model-dependent mass estimates \citep[e.g.][]{Dupuy2017, MBrandt2021}.

\section{Discussion}\label{sec:Discussion}
JWST/MIRI coronagraphic imaging recovered the companion orbiting HIP 79431 which was consistent with the solution predicted by \citet{Morgan2025}. The companion  was subsequently resolved as a close binary with a projected separation of $\approx$1~AU ($\approx$0.07$^{\prime\prime}$) using Keck/NIRC2 adaptive optics imaging. The identification of its binary nature parallels the recent discovery that Gliese~229~B \citep{Nakajima1995, Oppenheimer1995}, whose dynamical mass--luminosity discrepancy hinted at binarity \citep{MBrandt2021}, is itself a close binary. The binarity of Gliese~229~B was established by VLTI/GRAVITY interferometry and VLT/CRIRES+ spectroscopy \citep{Xuan2024}, and independently through Keck/NIRSPEC \citep{Whitebook2024}.\footnote{A few other brown dwarf companions with similar mass--luminosity discrepancies are also suspected of being unresolved binaries \citep[e.g.][]{Cheetham2018, Bowler2021A}.}

The discovery of HIP~79431~Bab builds on a long history of resolving ultracool binaries through high-resolution imaging with adaptive optics. Keck observations resolved some of the earliest known L dwarf pairs
\citep{Koerner1999}, as well as Gl~569Bab \citep{Martin2000},
Kelu-1AB \citep{Liu2005,Gelino2006}, and SDSS~J1534+1615AB
\citep{Liu2006}. Gemini North/Hokupa'a adaptive optics imaging
revealed HD~130948BC \citep{Potter2002}. Orbital monitoring of Gl~569Bab \citep{Lane2001}, 2MASS~J1534$-$2952AB \citep{Liu2008}, HD~130948BC \citep{Dupuy2009}, and Gl~417BC \citep{Dupuy2014} has yielded dynamical mass measurements that provide empirical tests of substellar evolutionary models. Moreover, larger monitoring programs have extended these tests across the stellar and substellar boundary \citep{Dupuy2017}. HIP~79431 is a particularly valuable addition to this sample because the metal-rich M dwarf also hosts an RV-detected giant planet, offering a rare chance to extend these tests of substellar models to super-solar metallicity in a system that formed a gas giant. To our knowledge, HIP~79431~Bab is also the closest brown dwarf binary to a star known to host a giant planet. The next closest example, the T1+T6 binary $\varepsilon$~Indi~Bab (\citealt{Scholz2003}; \citealt{McCaughrean2004}), orbits $\approx$1460~AU from $\varepsilon$~Ind~A, which hosts the super Jupiter $\varepsilon$~Ind~Ab at a semi-major axis of $\approx16$ au \citep{Feng2019, Matthews2024, Sanghi2026}.

Systems hosting warm Jupiters frequently harbor additional giant companions. \citet{Bryan2016} measured an occurrence rate of $49 \pm 10\%$ for outer giant planets and substellar companions in systems hosting warm Jupiters orbiting interior to the water ice line. Hot Jupiter hosts similarly exhibit a high incidence of outer giant planets and stellar companions \citep{Knutson2014,Bryan2016,Evans2016,Ngo2016,Shariat2026}. The prevalence of outer companions, together with the dynamically excited eccentricity distribution of warm Jupiters \citep{DongHuangTESS2021,Morgan2026a}, suggests that dynamical interactions with distant companions may play an important role in shaping the orbits of giant planets interior to the water ice line.  

Unlike hot Jupiters, warm Jupiters generally remain sufficiently distant from their host stars to avoid strong tidal circularization, allowing their eccentricities to retain signatures of past dynamical interactions. The eccentricity of HIP~79431~Ab ($e \approx 0.27$) may therefore reflect past dynamical interactions with HIP~79431~Bab. The mutual inclination between the outer companions and the inner giant planet is $34^{+40}_{-26}$$^\circ$, consistent with alignment within 1$\sigma$ but only weakly constrained because the Gaia DR4 astrometry only loosely constrain the orbital orientation of Ab. Additional astrometric measurements to refine the orbit of HIP~79431~Bab, together with measurements of the host star's rotation period and projected rotational velocity, could help constrain the system's three-dimensional architecture and assess whether the brown dwarf binary can plausibly account for the warm Jupiter's present eccentricity.

The host star is also metal rich ($[{\rm Fe/H}]=+0.4\pm0.1$; \citealt{Apps2010}), so assuming Ba and Bb formed in the same natal cloud they could be rare supersolar-metallicity brown dwarfs. Many brown dwarf benchmarks have near solar metallicity \citep[e.g.][]{Wang2022, xuan2024b}, which means the metallicity dependence of substellar atmospheres and cooling has rarely been tested. Higher metallicity raises the molecular opacity, alters the chemistry and clouds, and weakens collision-induced H$_2$ absorption in the $K$ band \citep{Liu2007,Phillips2024,mang2026}. In Figure~\ref{fig:Ks_H_CMD}, Ba and Bb lie $\approx$0.7~mag from the solar-metallicity Sonora Flame Skimmer track in $H-K_s$ and on the [M/H]~$=+0.5$, $\log g=5.0$ track \citep{mang2026}, consistent with metal-rich atmospheres. However, metallicity is degenerate with gravity and vertical mixing with only photometry points. HIP~79431~Ba and Bb are therefore exceptional targets for resolved near- and mid-infrared spectroscopy, which could break this degeneracy and test whether the pair shares the metallicity as its host star.

Ba and Bb are separated by only $\approx$1\,au in projection, so resolved astrometry will yield their individual dynamical masses on a relatively short timescale. Continued RVs and relative astrometry will pin down the outer orbit's eccentricity, orientation and mutual inclination, testing whether dynamical interactions shaped the system, while resolved spectroscopy will measure each component's metallicity. With an eccentric warm Jupiter and a dynamically characterized, potentially metal-rich brown dwarf binary, HIP~79431 links giant planet migration and substellar evolution within a single mature system.

\section{Conclusion}\label{sec:Conclusion}
We report the discovery of HIP~79431~Ba and Bb, a tight ($\approx$1\,au) brown-dwarf binary orbiting the nearby, metal-rich M dwarf HIP~79431~A, which also hosts the eccentric warm Jupiter HIP~79431~Ab. The key takeaways are:

\begin{itemize}[topsep=0pt, partopsep=0pt, itemsep=0pt, parsep=0pt]

\item JWST/MIRI coronagraphic (F1065C and F1550C) and Keck/NIRC2 ($H$ and $K_{s}$) imaging reveal the companion at $\approx 2\arcsec$ ($\approx$30\,au in projection) from the host, and NIRC2 resolves it into two components separated by $0\farcs070$ ($\approx$1.0\,au). Archival VLT/NACO imaging recovers the pair in 2016 and confirms common proper motion.

\item Ba+Bb accounts for the host star's astrometric ($a_{\rm tan}=9.89\pm0.52$\,m\,s$^{-1}$\,yr$^{-1}$) and radial ($\dot{\gamma}=9.6^{+1.5}_{-2.6}$\,m\,s$^{-1}$\,yr$^{-1}$) accelerations. A joint fit of the radial velocities, Hipparcos--Gaia DR4 astrometry, and relative astrometry gives a combined dynamical mass of $178^{+68}_{-68}\,M_{\rm Jup}$ and semi-major axis $a=47^{+14}_{-12}$\,au for Ba+Bb, and a minimum mass of $1.89\pm0.08\,M_{\rm Jup}$, a true mass below $2.8\,M_{\rm Jup}$ (95\%), and an eccentricity of $e=0.269^{+0.037}_{-0.040}$ for the warm Jupiter.

\item The photometry is consistent with a mid-to-late T+T dwarf pair. At an assumed age of 5~Gyr, the supersolar-metallicity, high-gravity Sonora Flame Skimmer models that best match the red $H-K_s$ colors and combined MIRI photometry of Ba and Bb give masses of $50.3\pm1.0\,M_{\rm Jup}$ for Ba and $45.1\pm1.2\,M_{\rm Jup}$ for Bb, with effective temperatures of $900\pm20$ and $800\pm20$\,K. If they share their host's composition ($[{\rm Fe/H}]=+0.4\pm0.1$), they are among the most metal-rich brown dwarfs with a dynamical mass.

\item At $\approx$30\,au, the massive brown dwarf pair is close enough to have shaped the warm Jupiter's orbit, making HIP~79431 a dynamically rich system for testing how outer companions sculpt the evolution of inner giant planets.

\item Resolved orbit monitoring will yield individual dynamical masses for Ba and Bb. Continued radial velocities, relative astrometry, and Gaia DR5 will help pin down the three-dimensional architecture of the system, and resolved spectroscopy will measure the metallicity and bolometric luminosity of each brown dwarf.

\end{itemize}

\section{acknowledgments}
MM is grateful to Beth Perriello and Jonathan Aguilar for conversations regarding the MIRI observational setup. 

J.W.X is thankful for support from the Heising-Simons Foundation 51 Pegasi b Fellowship (grant \#2025-5887).  This research has made use of the NASA Exoplanet Archive, which is operated by the California Institute of Technology, under contract with the National Aeronautics and Space Administration under the Exoplanet Exploration Program and \citet{Ochsenbein2000}, an online database with sources collected by the Centre de Données de Strasbourg (CDS). DZS acknowledges funding support from JWST GO 5959, which was provided by NASA through a grant from the Space Telescope Science Institute. 

This work is based on observations made with the NASA/ESA/CSA James Webb Space Telescope (GO 9091). The data were obtained from the Mikulski Archive for Space Telescopes at the Space Telescope Science Institute, which is operated by the Association of Universities for Research in Astronomy, Inc., under NASA contract NAS 5-03127 for JWST. STScI is operated by the Association of Universities for Research in Astronomy, Inc. under NASA contract NAS 5-26555. Some of the data presented herein were obtained at Keck Observatory, which is a private 501(c)3 non-profit organization operated as a scientific partnership among the California Institute of Technology, the University of California, and the National Aeronautics and Space Administration. The Observatory was made possible by the generous financial support of the W. M. Keck Foundation. The authors wish to recognize and acknowledge the very significant cultural role and reverence that the summit of Maunakea has always had within the Native Hawaiian community. We are most fortunate to have the opportunity to conduct observations from this mountain. This work is also based on archival observations collected with VLT/NACO at the European Southern Observatory under ESO programme 096.D-0818(A), obtained from the ESO Science Archive Facility.

This research has made use of the VizieR catalog access tool,
CDS, Strasbourg, France (doi:10.26093/cds/vizier). The
original description of the VizieR service was published in
\citet{Ochsenbein2000}. This work has made use of data from the European Space Agency (ESA) mission {\it Gaia} (\url{https://www.cosmos.esa.int/gaia}), processed by the {\it Gaia} Data Processing and Analysis Consortium (DPAC,
\url{https://www.cosmos.esa.int/web/gaia/dpac/consortium}). Funding for the DPAC has been provided by national institutions, in particular the institutions participating in the {\it Gaia} Multilateral Agreement. This research has made use of the SVO Filter Profile Service "Carlos Rodrigo", funded by MCIN/AEI/10.13039/501100011033/ through grant PID2023-146210NB-I00


\facilities{JWST (MIRI), Keck:I (HIRES), Keck:II (NIRC2), VLT:Antu (NACO), HIPPARCOS, Gaia}

\software{
\texttt{numpy} \citep{Harris2020},
\texttt{matplotlib} \citep{Hunter2007},
\texttt{corner} \citep{Foreman-Mackey2016},
\texttt{emcee} \citep{foremanmackey2013},
\texttt{pandas} \citep{reback2020pandas},
\texttt{astropy} \citep{Astropy2013,Astropy2018,Astropy2022},
\texttt{scipy} \citep{Virtanen2020},
\texttt{photutils} \citep{PhotutilsUsedVersion},
\texttt{jwst} \citep{JWSTPipelineUsedVersion},
\texttt{spaceKLIP} \citep{kammerer2022,carter2023},
\texttt{pyKLIP} \citep{wang2015},
\texttt{STPSF} \citep{perrin2014},
\texttt{astroquery} \citep{Ginsburg2019},
\texttt{synphot} \citep{synphot2018},
\texttt{Octofitter} \citep{Thompson2023}, 
\texttt{Julia} \citep{Bezanson2017},
\texttt{Pigeons} \citep{Surjanovic2025}, and
\texttt{species} \citep{Stolker2020}
}

\clearpage
\appendix
\section{Contrast Curves and Sensitivity}\label{sec:contrast_mass_sensitivity} 

\begin{figure}[!htb]
\begin{center}
{\includegraphics[width=\linewidth]{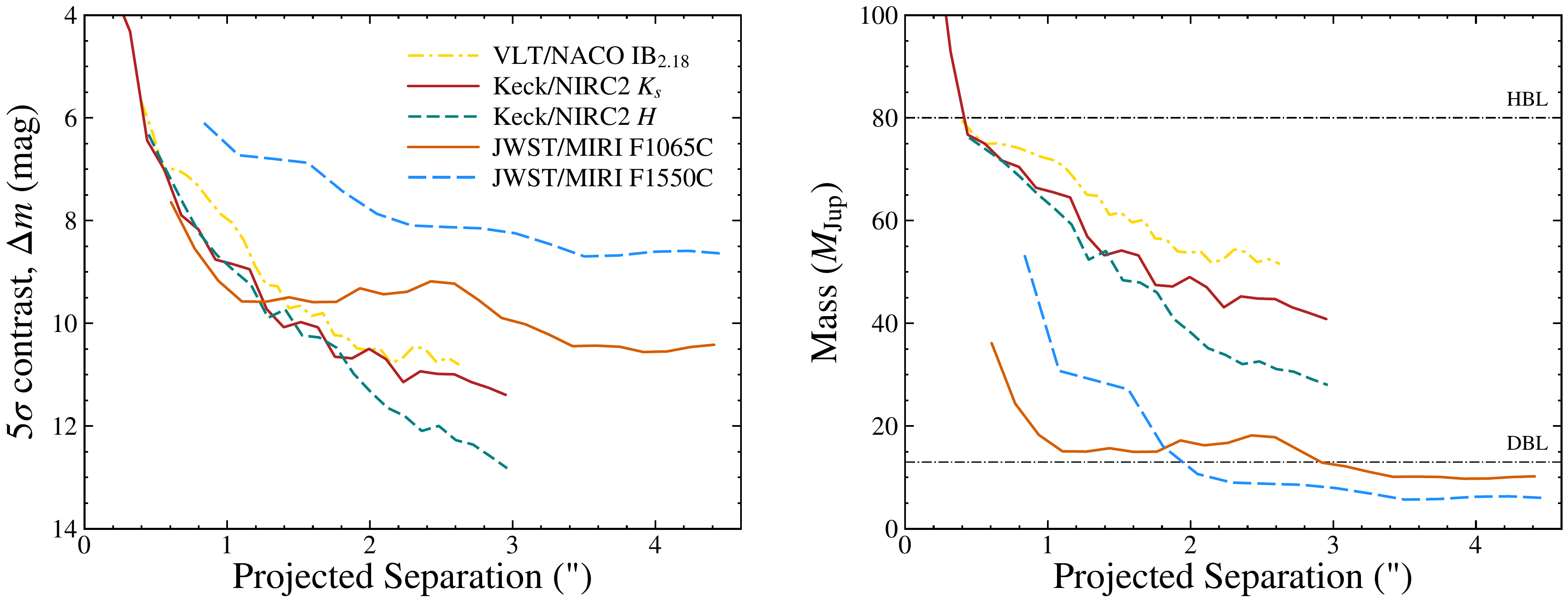}
\caption{\textbf{Left:} Nominal $5\sigma$ contrast limits for HIP~79431 from VLT/NACO, Keck-II/NIRC2, and JWST/MIRI imaging as a function of projected angular separation. \textbf{Right:} Corresponding companion-mass limits calculated with \texttt{species}, assuming an age of 5~Gyr and a distance of 14.58~pc. The horizontal dash-dotted lines indicate the nominal hydrogen-burning limit (HBL; $80\,M_{\mathrm{Jup}}$) and deuterium-burning limit (DBL; $13\,M_{\mathrm{Jup}}$).}\label{fig:contrast_curves}} 

\end{center}
\end{figure}

Here, we present contrast limits for all of the imaging obtained for HIP 79431 in Figure \ref{fig:contrast_curves}. We measured the sensitivity to additional companions using $5\sigma$ contrast curves, accounting for the small number of independent resolution elements at small angular separations \citep{mawet2014}. We converted the limiting magnitudes to companion mass limits assuming the object was at a distance of 14.58~pc and had an age of 5~Gyr using \texttt{species} \citep{Stolker2020} and the ATMO \citep{Phillips2020} and BT-Settl \citep{allard2014} evolutionary models, with synthetic photometry calculated in the observed passbands. We adopted ATMO wherever the limits fell within its model grid and used BT-Settl for the brighter limits at small separations beyond ATMO's upper-mass boundary. For MIRI, we preserved the calibrated limiting fluxes and calculated the corresponding contrasts relative to the synthetic primary magnitudes. The 5~Gyr age is an assumed reference value, and the resulting masses are conditional on age, model composition, and the assumption of a single coeval companion.

MIRI provides the deepest sensitivity to cool, low-mass companions at wider separations. At $2\arcsec$ ($\approx29$~au), the F1065C and F1550C curves reach contrasts of 9.37 and 7.78~mag, corresponding to mass limits of $\approx$ 17 and 12~$M_{\rm Jup}$, respectively. At $4\arcsec$ ($\approx58$~au), the limits improve to approximately 10 and 6~$M_{\rm Jup}$. The stronger mass sensitivity of F1550C at these separations reflects the predicted mid-infrared emission of cool companions. The near-infrared observations complement MIRI with sensitivity to higher-mass companions closer to the primary. NIRC2 $K_s$ imaging extends inward to $0\farcs20$ ($\approx2.9$~au), where the BT-Settl conversion gives a limiting mass of $\approx$ 119~$M_{\rm Jup}$. At $2\arcsec$, the $K_s$ and coronagraphic $H$ sequences reach $\approx$ 49 and 38~$M_{\rm Jup}$, respectively, with the analyzed curves extending to about $3\arcsec$ ($\approx43$~au). The shallower NACO IB\_2.18 observations reach $\approx$ 54~$M_{\rm Jup}$ at $2\arcsec$ and primarily provide an independent archival detection and a longer astrometric baseline for the known pair.

\clearpage
\newpage
\section{Orbit Fit PARAMETERS}\label{sec:Orbit_Fit_PARAMETERS} 
\begin{figure}[!htb]
\begin{center}
{\includegraphics[width=0.90\linewidth]{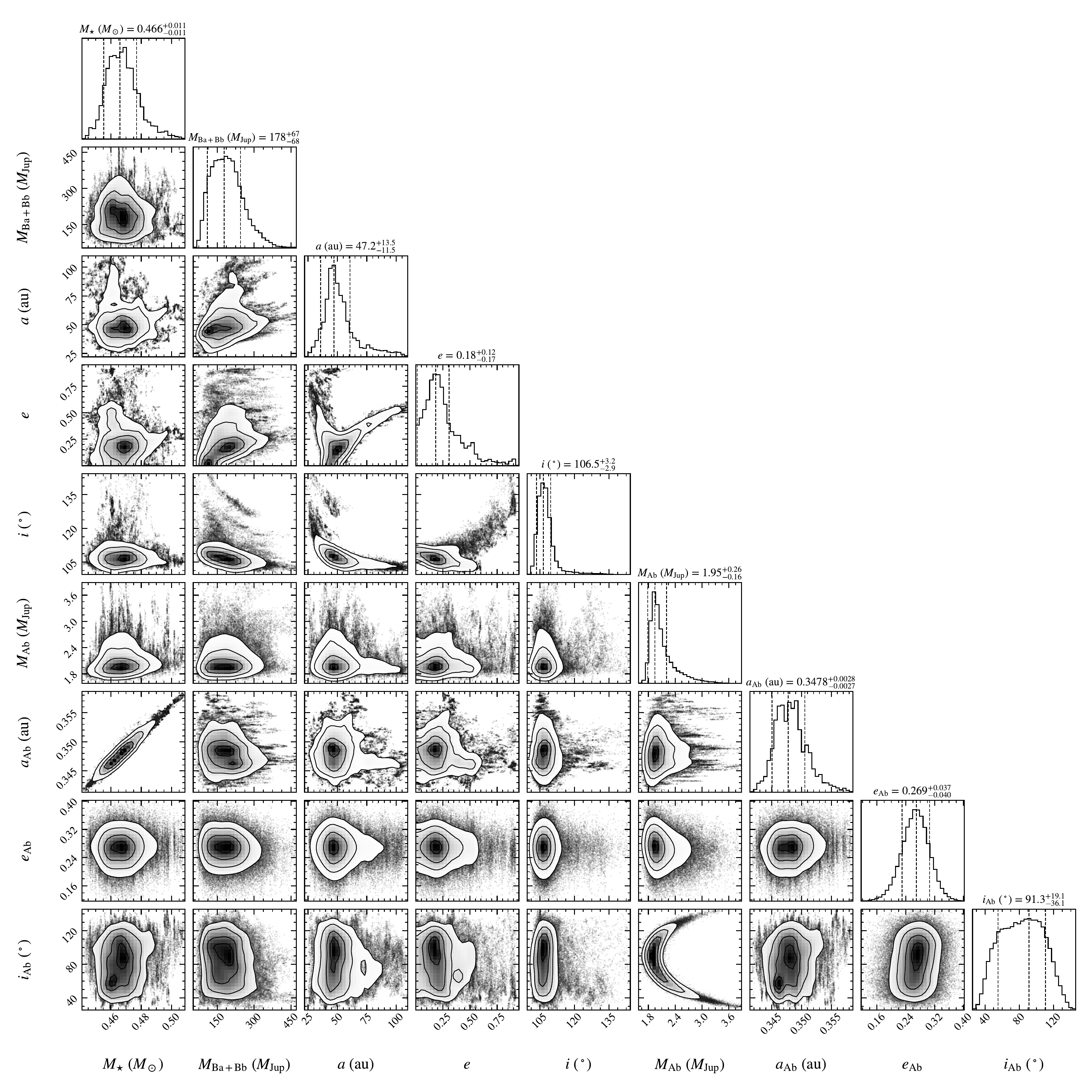}
\caption{Joint posterior distributions and covariances between model parameters from the joint \texttt{Octofitter} fit of HIP~79431~Ab and Ba+Bb. The host-star mass ($M_{\star}$, in $M_\odot$), the combined mass ($M_{\rm Ba+Bb}$, in $M_{\rm Jup}$), semimajor axis ($a$, in au), eccentricity ($e$), and inclination ($i$, in degrees) of Ba+Bb, and the mass ($M_{\rm Ab}$, in $M_{\rm Jup}$), semimajor axis ($a_{\rm Ab}$, in au), eccentricity ($e_{\rm Ab}$), and inclination ($i_{\rm Ab}$, in degrees) of the warm Jupiter are displayed. Dashed lines mark the 16th, 50th, and 84th percentiles, and the titles give the MAP and 68\% interval.}\label{fig:corner_plot}} 
\end{center}
\end{figure}

Below we show the joint posterior distributions of model parameters for the inner warm Jupiter HIP 79431~Ab, and the combined binary brown dwarf HIP 79431~Bab. The correlation between all pairs of fitted orbital parameters are displayed as a corner plot in Figure \ref{fig:corner_plot}. The corner plot shows that the semimajor axis and inclination of Ba+Bb are strongly anticorrelated, since wider orbits need to be closer to edge-on to match the observed arc, and the dynamical mass of Ba+Bb increases with semimajor axis. For Ab, the RVs fix the minimum mass, so the true mass and inclination follow a narrow curve, and the Gaia DR4 astrometry rule out near face-on orbits, limiting the true mass to $M_{\rm Ab}<2.8~M_{\rm Jup}$. 

\clearpage
\newpage

\bibliography{sample63}{}

@ARTICLE{vanLeeuwen2007,
       author = {{van Leeuwen}, F.},
        title = "{Validation of the new Hipparcos reduction}",
      journal = {\aap},
         year = 2007,
        month = nov,
       volume = {474},
       number = {2},
        pages = {653-664},
          doi = {10.1051/0004-6361:20078357},
archivePrefix = {arXiv},
       eprint = {0708.1752},
 primaryClass = {astro-ph},
       adsurl = {https://ui.adsabs.harvard.edu/abs/2007A&A...474..653V}
}

@article{serviceNewDistortionSolution_2016,
	title = {A {New} {Distortion} {Solution} for {NIRC2} on the {Keck} {II} {Telescope}},
	volume = {128},
	issn = {0004-6280, 1538-3873},
	url = {https://iopscience.iop.org/article/10.1088/1538-3873/128/967/095004},
	doi = {10.1088/1538-3873/128/967/095004},
	number = {967},
	urldate = {2020-04-29},
	journal = {Publications of the Astronomical Society of the Pacific},
	author = {Service, M. and Lu, J. R. and Campbell, R. and Sitarski, B. N. and Ghez, A. M. and Anderson, J.},
	month = sep,
	year = {2016},
	pages = {095004},
}

@ARTICLE{BailerJones2021,
       author = {{Bailer-Jones}, C.~A.~L. and {Rybizki}, J. and {Fouesneau}, M. and {Demleitner}, M. and {Andrae}, R.},
        title = "{Estimating Distances from Parallaxes. V. Geometric and Photogeometric Distances to 1.47 Billion Stars in Gaia Early Data Release 3}",
      journal = {\aj},
         year = 2021,
        month = mar,
       volume = {161},
       number = {3},
          eid = {147},
        pages = {147},
          doi = {10.3847/1538-3881/abd806},
archivePrefix = {arXiv},
       eprint = {2012.05220},
 primaryClass = {astro-ph.SR},
       adsurl = {https://ui.adsabs.harvard.edu/abs/2021AJ....161..147B}
}

@ARTICLE{Stassun2019,
       author = {{Stassun}, Keivan G. and {Oelkers}, Ryan J. and {Paegert}, Martin and {Torres}, Guillermo and {Pepper}, Joshua and {De Lee}, Nathan and {Collins}, Kevin and {Latham}, David W. and {Muirhead}, Philip S. and {Chittidi}, Jay and {Rojas-Ayala}, B{\'a}rbara and {Fleming}, Scott W. and {Rose}, Mark E. and {Tenenbaum}, Peter and {Ting}, Eric B. and {Kane}, Stephen R. and {Barclay}, Thomas and {Bean}, Jacob L. and {Brassuer}, C.~E. and {Charbonneau}, David and {Ge}, Jian and {Lissauer}, Jack J. and {Mann}, Andrew W. and {McLean}, Brian and {Mullally}, Susan and {Narita}, Norio and {Plavchan}, Peter and {Ricker}, George R. and {Sasselov}, Dimitar and {Seager}, S. and {Sharma}, Sanjib and {Shiao}, Bernie and {Sozzetti}, Alessandro and {Stello}, Dennis and {Vanderspek}, Roland and {Wallace}, Geoff and {Winn}, Joshua N.},
        title = "{The Revised TESS Input Catalog and Candidate Target List}",
      journal = {\aj},
         year = 2019,
        month = oct,
       volume = {158},
       number = {4},
          eid = {138},
        pages = {138},
          doi = {10.3847/1538-3881/ab3467},
archivePrefix = {arXiv},
       eprint = {1905.10694},
 primaryClass = {astro-ph.SR},
       adsurl = {https://ui.adsabs.harvard.edu/abs/2019AJ....158..138S}
}

@ARTICLE{Fulton2018,
       author = {{Fulton}, Benjamin J. and {Petigura}, Erik A. and {Blunt}, Sarah and {Sinukoff}, Evan},
        title = "{RadVel: The Radial Velocity Modeling Toolkit}",
      journal = {\pasp},
         year = 2018,
        month = apr,
       volume = {130},
       number = {986},
        pages = {044504},
          doi = {10.1088/1538-3873/aaaaa8},
archivePrefix = {arXiv},
       eprint = {1801.01947},
 primaryClass = {astro-ph.IM},
       adsurl = {https://ui.adsabs.harvard.edu/abs/2018PASP..130d4504F}
}

@ARTICLE{Harris2020,
       author = {{Harris}, Charles R. and {Millman}, K. Jarrod and {van der Walt}, St{\'e}fan J. and {Gommers}, Ralf and {Virtanen}, Pauli and {Cournapeau}, David and {Wieser}, Eric and {Taylor}, Julian and {Berg}, Sebastian and {Smith}, Nathaniel J. and {Kern}, Robert and {Picus}, Matti and {Hoyer}, Stephan and {van Kerkwijk}, Marten H. and {Brett}, Matthew and {Haldane}, Allan and {del R{\'\i}o}, Jaime Fern{\'a}ndez and {Wiebe}, Mark and {Peterson}, Pearu and {G{\'e}rard-Marchant}, Pierre and {Sheppard}, Kevin and {Reddy}, Tyler and {Weckesser}, Warren and {Abbasi}, Hameer and {Gohlke}, Christoph and {Oliphant}, Travis E.},
        title = "{Array programming with NumPy}",
      journal = {\nat},
         year = 2020,
        month = sep,
       volume = {585},
       number = {7825},
        pages = {357-362},
          doi = {10.1038/s41586-020-2649-2},
archivePrefix = {arXiv},
       eprint = {2006.10256},
 primaryClass = {cs.MS},
       adsurl = {https://ui.adsabs.harvard.edu/abs/2020Natur.585..357H}
}

@ARTICLE{Hunter2007,
       author = {{Hunter}, John D.},
        title = "{Matplotlib: A 2D Graphics Environment}",
      journal = {Computing in Science and Engineering},
         year = 2007,
        month = may,
       volume = {9},
       number = {3},
        pages = {90-95},
          doi = {10.1109/MCSE.2007.55},
       adsurl = {https://ui.adsabs.harvard.edu/abs/2007CSE.....9...90H}
}

@ARTICLE{Foreman-Mackey2016,
       author = {{Foreman-Mackey}, Daniel},
        title = "{corner.py: Scatterplot matrices in Python}",
      journal = {The Journal of Open Source Software},
         year = 2016,
        month = jun,
       volume = {1},
        pages = {24},
          doi = {10.21105/joss.00024},
       adsurl = {https://ui.adsabs.harvard.edu/abs/2016JOSS....1...24F}
}

@software{reback2020pandas,
    author       = {The pandas development team},
    title        = {pandas-dev/pandas: Pandas},
    month        = feb,
    year         = 2020,
    publisher    = {Zenodo},
    version      = {latest},
    doi          = {10.5281/zenodo.3509134},
    url          = {https://doi.org/10.5281/zenodo.3509134}
}

@ARTICLE{Nakajima1995,
       author = {{Nakajima}, T. and {Oppenheimer}, B.~R. and {Kulkarni}, S.~R. and {Golimowski}, D.~A. and {Matthews}, K. and {Durrance}, S.~T.},
        title = "{Discovery of a cool brown dwarf}",
      journal = {\nat},
         year = 1995,
        month = nov,
       volume = {378},
       number = {6556},
        pages = {463-465},
          doi = {10.1038/378463a0},
       adsurl = {https://scixplorer.org/abs/1995Natur.378..463N}
}

@ARTICLE{Oppenheimer1995,
       author = {{Oppenheimer}, B.~R. and {Kulkarni}, S.~R. and {Matthews}, K. and {Nakajima}, T.},
        title = "{Infrared Spectrum of the Cool Brown Dwarf Gl 229B}",
      journal = {Science},
         year = 1995,
        month = dec,
       volume = {270},
       number = {5241},
        pages = {1478-1479},
          doi = {10.1126/science.270.5241.1478},
       adsurl = {https://scixplorer.org/abs/1995Sci...270.1478O}
}

@ARTICLE{Wang2022,
       author = {{Wang}, Ji and {Kolecki}, Jared R. and {Ruffio}, Jean-Baptiste and {Wang}, Jason J. and {Mawet}, Dimitri and {Baker}, Ashley and {Bartos}, Randall and {Blake}, Geoffrey A. and {Bond}, Charlotte Z. and {Calvin}, Benjamin and et al.},
        title = "{Retrieving the C and O Abundances of HR 7672 AB: A Solar-type Primary Star with a Benchmark Brown Dwarf}",
      journal = {\aj},
         year = 2022,
        month = apr,
       volume = {163},
       number = {4},
          eid = {189},
        pages = {189},
          doi = {10.3847/1538-3881/ac56e2},
archivePrefix = {arXiv},
       eprint = {2202.02477},
 primaryClass = {astro-ph.EP},
       adsurl = {https://scixplorer.org/abs/2022AJ....163..189W}
}

@ARTICLE{Feng2019,
       author = {{Feng}, Fabo and {Anglada-Escud{\'e}}, Guillem and {Tuomi}, Mikko and {Jones}, Hugh R.~A. and {Chanam{\'e}}, Julio and {Butler}, Paul R. and {Janson}, Markus},
        title = "{Detection of the nearest Jupiter analogue in radial velocity and astrometry data}",
      journal = {\mnras},
         year = 2019,
        month = dec,
       volume = {490},
       number = {4},
        pages = {5002-5016},
          doi = {10.1093/mnras/stz2912},
archivePrefix = {arXiv},
       eprint = {1910.06804},
 primaryClass = {astro-ph.EP},
       adsurl = {https://scixplorer.org/abs/2019MNRAS.490.5002F}
}

@ARTICLE{Sanghi2026,
       author = {{Sanghi}, Aniket and {Thompson}, William and {Mang}, James and {Xuan}, Jerry W. and {Mawet}, Dimitri and {Ruffio}, Jean-Baptiste and {Zhang}, Yapeng and {Wang}, Jason J. and {Morley}, Caroline V. and {Nielsen}, Eric and et al.},
        title = "{Worlds Next Door. IV. Mapping the Late Stages of Giant Planet Evolution with a Precise Dynamical Mass and Luminosity for ϵ Ind Ab}",
      journal = {\aj},
         year = 2026,
        month = aug,
       volume = {172},
       number = {2},
          eid = {115},
        pages = {115},
          doi = {10.3847/1538-3881/ae74c8},
archivePrefix = {arXiv},
       eprint = {2603.08787},
 primaryClass = {astro-ph.EP},
       adsurl = {https://scixplorer.org/abs/2026AJ....172..115S}
}

@ARTICLE{MBrandt2021,
       author = {{Brandt}, G. Mirek and {Dupuy}, Trent J. and {Li}, Yiting and {Chen}, Minghan and {Brandt}, Timothy D. and {Wong}, Tin Long Sunny and {Currie}, Thayne and {Bowler}, Brendan P. and {Liu}, Michael C. and {Best}, William M.~J. and et al.},
        title = "{Improved Dynamical Masses for Six Brown Dwarf Companions Using Hipparcos and Gaia EDR3}",
      journal = {\aj},
         year = 2021,
        month = dec,
       volume = {162},
       number = {6},
          eid = {301},
        pages = {301},
          doi = {10.3847/1538-3881/ac273e},
archivePrefix = {arXiv},
       eprint = {2109.07525},
 primaryClass = {astro-ph.SR},
       adsurl = {https://scixplorer.org/abs/2021AJ....162..301B}
}

@ARTICLE{Bowler2021B,
       author = {{Bowler}, Brendan P. and {Cochran}, William D. and {Endl}, Michael and {Franson}, Kyle and {Brandt}, Timothy D. and {Dupuy}, Trent J. and {MacQueen}, Phillip J. and {Kratter}, Kaitlin M. and {Mawet}, Dimitri and {Ruane}, Garreth},
        title = "{The McDonald Accelerating Stars Survey (MASS): White Dwarf Companions Accelerating the Sun-like Stars 12 Psc and HD 159062}",
      journal = {\aj},
         year = 2021,
        month = mar,
       volume = {161},
       number = {3},
          eid = {106},
        pages = {106},
          doi = {10.3847/1538-3881/abd243},
archivePrefix = {arXiv},
       eprint = {2012.04847},
 primaryClass = {astro-ph.SR},
       adsurl = {https://ui.adsabs.harvard.edu/abs/2021AJ....161..106B}
}

@ARTICLE{Cheetham2018,
       author = {{Cheetham}, A. and {S{\'e}gransan}, D. and {Peretti}, S. and {Delisle}, J.-B. and {Hagelberg}, J. and {Beuzit}, J.-L. and {Forveille}, T. and {Marmier}, M. and {Udry}, S. and {Wildi}, F.},
        title = "{Direct imaging of an ultracool substellar companion to the exoplanet host star HD 4113 A}",
      journal = {\aap},
         year = 2018,
        month = jun,
       volume = {614},
          eid = {A16},
        pages = {A16},
          doi = {10.1051/0004-6361/201630136},
archivePrefix = {arXiv},
       eprint = {1712.05217},
 primaryClass = {astro-ph.EP},
       adsurl = {https://scixplorer.org/abs/2018A&A...614A..16C}
}

@ARTICLE{Bowler2021A,
       author = {{Bowler}, Brendan P. and {Endl}, Michael and {Cochran}, William D. and {MacQueen}, Phillip J. and {Crepp}, Justin R. and {Doppmann}, Greg W. and {Dulz}, Shannon and {Brandt}, Timothy D. and {Mirek Brandt}, G. and {Li}, Yiting and {Dupuy}, Trent J. and {Franson}, Kyle and {Kratter}, Kaitlin M. and {Morley}, Caroline V. and {Zhou}, Yifan},
        title = "{The McDonald Accelerating Stars Survey (MASS): Discovery of a Long-period Substellar Companion Orbiting the Old Solar Analog HD 47127}",
      journal = {\apjl},
         year = 2021,
        month = jun,
       volume = {913},
       number = {2},
          eid = {L26},
        pages = {L26},
          doi = {10.3847/2041-8213/abfec8},
archivePrefix = {arXiv},
       eprint = {2105.01255},
 primaryClass = {astro-ph.SR},
       adsurl = {https://ui.adsabs.harvard.edu/abs/2021ApJ...913L..26B}
}

@ARTICLE{Matthews2024,
       author = {{Matthews}, E.~C. and {Carter}, A.~L. and {Pathak}, P. and {Morley}, C.~V. and {Phillips}, M.~W. and {P.~M.}, S. Krishanth and {Feng}, F. and {Bonse}, M.~J. and {Boogaard}, L.~A. and {Burt}, J.~A. and {Crossfield}, I.~J.~M. and {Douglas}, E.~S. and {Henning}, Th. and {Hom}, J. and {Ko}, C. -L. and {Kasper}, M. and {Lagrange}, A. -M. and {Petit dit de la Roche}, D. and {Philipot}, F.},
        title = "{A temperate super-Jupiter imaged with JWST in the mid-infrared}",
      journal = {\nat},
         year = 2024,
        month = sep,
       volume = {633},
       number = {8031},
        pages = {789-792},
          doi = {10.1038/s41586-024-07837-8},
       adsurl = {https://ui.adsabs.harvard.edu/abs/2024Natur.633..789M}
}

@ARTICLE{Ngo2016,
       author = {{Ngo}, Henry and {Knutson}, Heather A. and {Hinkley}, Sasha and {Bryan}, Marta and {Crepp}, Justin R. and {Batygin}, Konstantin and {Crossfield}, Ian and {Hansen}, Brad and {Howard}, Andrew W. and {Johnson}, John A. and {Mawet}, Dimitri and {Morton}, Timothy D. and {Muirhead}, Philip S. and {Wang}, Ji},
        title = "{Friends of Hot Jupiters. IV. Stellar Companions Beyond 50 au Might Facilitate Giant Planet Formation, but Most are Unlikely to Cause Kozai-Lidov Migration}",
      journal = {\apj},
         year = 2016,
        month = aug,
       volume = {827},
       number = {1},
          eid = {8},
        pages = {8},
          doi = {10.3847/0004-637X/827/1/8},
archivePrefix = {arXiv},
       eprint = {1606.07102},
 primaryClass = {astro-ph.EP},
       adsurl = {https://ui.adsabs.harvard.edu/abs/2016ApJ...827....8N}
}

@ARTICLE{Knutson2014,
       author = {{Knutson}, Heather A. and {Fulton}, Benjamin J. and {Montet}, Benjamin T. and {Kao}, Melodie and {Ngo}, Henry and {Howard}, Andrew W. and {Crepp}, Justin R. and {Hinkley}, Sasha and {Bakos}, Gaspar {\'A}. and {Batygin}, Konstantin and {Johnson}, John Asher and {Morton}, Timothy D. and {Muirhead}, Philip S.},
        title = "{Friends of Hot Jupiters. I. A Radial Velocity Search for Massive, Long-period Companions to Close-in Gas Giant Planets}",
      journal = {\apj},
         year = 2014,
        month = apr,
       volume = {785},
       number = {2},
          eid = {126},
        pages = {126},
          doi = {10.1088/0004-637X/785/2/126},
archivePrefix = {arXiv},
       eprint = {1312.2954},
 primaryClass = {astro-ph.EP},
       adsurl = {https://ui.adsabs.harvard.edu/abs/2014ApJ...785..126K}
}

@ARTICLE{Bryan2016,
       author = {{Bryan}, Marta L. and {Knutson}, Heather A. and {Howard}, Andrew W. and {Ngo}, Henry and {Batygin}, Konstantin and {Crepp}, Justin R. and {Fulton}, B.~J. and {Hinkley}, Sasha and {Isaacson}, Howard and {Johnson}, John A. and {Marcy}, Geoffry W. and {Wright}, Jason T.},
        title = "{Statistics of Long Period Gas Giant Planets in Known Planetary Systems}",
      journal = {\apj},
         year = 2016,
        month = apr,
       volume = {821},
       number = {2},
          eid = {89},
        pages = {89},
          doi = {10.3847/0004-637X/821/2/89},
archivePrefix = {arXiv},
       eprint = {1601.07595},
 primaryClass = {astro-ph.EP},
       adsurl = {https://ui.adsabs.harvard.edu/abs/2016ApJ...821...89B}
}

@ARTICLE{Brandt2021,
       author = {{Brandt}, Timothy D.},
        title = "{The Hipparcos-Gaia Catalog of Accelerations: Gaia EDR3 Edition}",
      journal = {\apjs},
         year = 2021,
        month = jun,
       volume = {254},
       number = {2},
          eid = {42},
        pages = {42},
          doi = {10.3847/1538-4365/abf93c},
archivePrefix = {arXiv},
       eprint = {2105.11662},
 primaryClass = {astro-ph.GA},
       adsurl = {https://ui.adsabs.harvard.edu/abs/2021ApJS..254...42B}
}

@ARTICLE{Stolker2020,
       author = {{Stolker}, T. and {Quanz}, S.~P. and {Todorov}, K.~O. and {K{\"u}hn}, J. and {Molli{\`e}re}, P. and {Meyer}, M.~R. and {Currie}, T. and {Daemgen}, S. and {Lavie}, B.},
        title = "{MIRACLES: atmospheric characterization of directly imaged planets and substellar companions at 4-5 {\ensuremath{\mu}}m. I. Photometric analysis of {\ensuremath{\beta}} Pic b, HIP 65426 b, PZ Tel B, and HD 206893 B}",
      journal = {\aap},
         year = 2020,
        month = mar,
       volume = {635},
          eid = {A182},
        pages = {A182},
          doi = {10.1051/0004-6361/201937159},
archivePrefix = {arXiv},
       eprint = {1912.13316},
 primaryClass = {astro-ph.EP},
       adsurl = {https://ui.adsabs.harvard.edu/abs/2020A&A...635A.182S}
}

@ARTICLE{Phillips2020,
       author = {{Phillips}, M.~W. and {Tremblin}, P. and {Baraffe}, I. and {Chabrier}, G. and {Allard}, N.~F. and {Spiegelman}, F. and {Goyal}, J.~M. and {Drummond}, B. and {H{\'e}brard}, E.},
        title = "{A new set of atmosphere and evolution models for cool T-Y brown dwarfs and giant exoplanets}",
      journal = {\aap},
         year = 2020,
        month = may,
       volume = {637},
          eid = {A38},
        pages = {A38},
          doi = {10.1051/0004-6361/201937381},
archivePrefix = {arXiv},
       eprint = {2003.13717},
 primaryClass = {astro-ph.SR},
       adsurl = {https://ui.adsabs.harvard.edu/abs/2020A&A...637A..38P}
}

@INPROCEEDINGS{Allard2014,
       author = {{Allard}, F.},
        title = "{The BT-Settl Model Atmospheres for Stars, Brown Dwarfs and Planets}",
    booktitle = {Exploring the Formation and Evolution of Planetary Systems},
         year = 2014,
       editor = {{Booth}, Mark and {Matthews}, Brenda C. and {Graham}, James R.},
       series = {IAU Symposium},
       volume = {299},
        month = jan,
        pages = {271-272},
          doi = {10.1017/S1743921313008545},
       adsurl = {https://ui.adsabs.harvard.edu/abs/2014IAUS..299..271A}
}

@ARTICLE{RasioFord1996,
       author = {{Rasio}, Frederic A. and {Ford}, Eric B.},
        title = "{Dynamical instabilities and the formation of extrasolar planetary systems}",
      journal = {Science},
         year = 1996,
        month = nov,
       volume = {274},
        pages = {954-956},
          doi = {10.1126/science.274.5289.954},
       adsurl = {https://ui.adsabs.harvard.edu/abs/1996Sci...274..954R}
}

@ARTICLE{FischerValenti2005,
       author = {{Fischer}, Debra A. and {Valenti}, Jeff},
        title = "{The Planet-Metallicity Correlation}",
      journal = {\apj},
         year = 2005,
        month = apr,
       volume = {622},
       number = {2},
        pages = {1102-1117},
          doi = {10.1086/428383},
       adsurl = {https://ui.adsabs.harvard.edu/abs/2005ApJ...622.1102F}
}

@ARTICLE{Santos2004,
       author = {{Santos}, N.~C. and {Israelian}, G. and {Mayor}, M.},
        title = "{Spectroscopic [Fe/H] for 98 extra-solar planet-host stars.  Exploring the probability of planet formation}",
      journal = {\aap},
         year = 2004,
        month = mar,
       volume = {415},
        pages = {1153-1166},
          doi = {10.1051/0004-6361:20034469},
archivePrefix = {arXiv},
       eprint = {astro-ph/0311541},
 primaryClass = {astro-ph},
       adsurl = {https://ui.adsabs.harvard.edu/abs/2004A&A...415.1153S}
}

@ARTICLE{Johnson2010,
       author = {{Johnson}, John Asher and {Aller}, Kimberly M. and {Howard}, Andrew W. and {Crepp}, Justin R.},
        title = "{Giant Planet Occurrence in the Stellar Mass-Metallicity Plane}",
      journal = {\pasp},
         year = 2010,
        month = aug,
       volume = {122},
       number = {894},
        pages = {905},
          doi = {10.1086/655775},
archivePrefix = {arXiv},
       eprint = {1005.3084},
 primaryClass = {astro-ph.EP},
       adsurl = {https://ui.adsabs.harvard.edu/abs/2010PASP..122..905J}
}

@ARTICLE{Petigura2018,
       author = {{Petigura}, Erik A. and {Marcy}, Geoffrey W. and {Winn}, Joshua N. and {Weiss}, Lauren M. and {Fulton}, Benjamin J. and {Howard}, Andrew W. and {Sinukoff}, Evan and {Isaacson}, Howard and {Morton}, Timothy D. and {Johnson}, John Asher},
        title = "{The California-Kepler Survey. IV. Metal-rich Stars Host a Greater Diversity of Planets}",
      journal = {\aj},
         year = 2018,
        month = feb,
       volume = {155},
       number = {2},
          eid = {89},
        pages = {89},
          doi = {10.3847/1538-3881/aaa54c},
archivePrefix = {arXiv},
       eprint = {1712.04042},
 primaryClass = {astro-ph.EP},
       adsurl = {https://ui.adsabs.harvard.edu/abs/2018AJ....155...89P}
}

@ARTICLE{DawsonMurray-Clay2013,
       author = {{Dawson}, Rebekah I. and {Murray-Clay}, Ruth A.},
        title = "{Giant Planets Orbiting Metal-rich Stars Show Signatures of Planet-Planet Interactions}",
      journal = {\apjl},
         year = 2013,
        month = apr,
       volume = {767},
       number = {2},
          eid = {L24},
        pages = {L24},
          doi = {10.1088/2041-8205/767/2/L24},
archivePrefix = {arXiv},
       eprint = {1302.6244},
 primaryClass = {astro-ph.EP},
       adsurl = {https://ui.adsabs.harvard.edu/abs/2013ApJ...767L..24D}
}

@ARTICLE{wizinowich2000,
       author = {{Wizinowich}, P. and {Acton}, D.~S. and {Shelton}, C. and {Stomski}, P. and {Gathright}, J. and {Ho}, K. and {Lupton}, W. and {Tsubota}, K. and {Lai}, O. and {Max}, C. and {Brase}, J. and {An}, J. and {Avicola}, K. and {Olivier}, S. and {Gavel}, D. and {Macintosh}, B. and {Ghez}, A. and {Larkin}, J.},
        title = "{First Light Adaptive Optics Images from the Keck II Telescope: A New Era of High Angular Resolution Imagery}",
      journal = {\pasp},
         year = 2000,
        month = mar,
       volume = {112},
       number = {769},
        pages = {315-319},
          doi = {10.1086/316543},
       adsurl = {https://ui.adsabs.harvard.edu/abs/2000PASP..112..315W}
}

@ARTICLE{Bryant2023,
       author = {{Bryant}, Edward M. and {Bayliss}, Daniel and {Van Eylen}, Vincent},
        title = "{The occurrence rate of giant planets orbiting low-mass stars with TESS}",
      journal = {\mnras},
         year = 2023,
        month = may,
       volume = {521},
       number = {3},
        pages = {3663-3681},
          doi = {10.1093/mnras/stad626},
archivePrefix = {arXiv},
       eprint = {2303.00659},
 primaryClass = {astro-ph.EP},
       adsurl = {https://ui.adsabs.harvard.edu/abs/2023MNRAS.521.3663B}
}

@ARTICLE{Morgan2026a,
       author = {{Morgan}, Marvin and {Bowler}, Brendan P. and {Tran}, Quang H.},
        title = "{Exploring Warm Jupiter Migration Pathways with Eccentricities. II. Correlations with Host Star Properties and Orbital Separation}",
      journal = {\aj},
         year = 2026,
        month = jan,
       volume = {171},
       number = {1},
          eid = {19},
        pages = {19},
          doi = {10.3847/1538-3881/ae0e16},
archivePrefix = {arXiv},
       eprint = {2510.02591},
 primaryClass = {astro-ph.EP},
       adsurl = {https://scixplorer.org/abs/2026AJ....171...19M}
}

@ARTICLE{Zhang2026,
       author = {{Zhang}, Jingwen and {Huber}, Daniel and {Bottom}, Michael and {Weiss}, Lauren M. and {Xuan}, Jerry W. and {Kraus}, Adam L. and {Hsu}, Chih-Chun and {Wang}, Jason J. and {Dai}, Fei and {Horstman}, Katelyn and {Baker}, Ashley and {Bartos}, Randall and {Calvin}, Benjamin and {Cetre}, Sylvain and {Clark}, Catherine A. and {Ciardi}, David R. and {Delorme}, Jacques-Robert and {Doppmann}, Gregory W. and {Echeverri}, Daniel and {Finnerty}, Luke and {Fitzgerald}, Michael P. and {Howell}, Steve B. and {Isaacson}, Howard and {Jovanovic}, Nemanja and {Lester}, Kathryn V. and {Liberman}, Joshua and {L{\'o}pez}, Ronald A. and {Mawet}, Dimitri and {Morris}, Evan and {Pezzato-Rovner}, Jacklyn and {Ruffio}, Jean-Baptiste and {Sappey}, Ben and {Schofield}, Tobias and {Skemer}, Andrew and {Wallace}, J. Kent and {Wang}, Ji and {Xin}, Yinzi and {Van Zandt}, Judah},
        title = "{Dynamical Architectures of S-type Transiting Planets in Binaries. II. A Dichotomy in Orbital Alignment of Small Planets in Close Binary Systems}",
      journal = {\aj},
         year = 2026,
        month = feb,
       volume = {171},
       number = {2},
          eid = {77},
        pages = {77},
          doi = {10.3847/1538-3881/ae2309},
archivePrefix = {arXiv},
       eprint = {2509.25332},
 primaryClass = {astro-ph.EP},
       adsurl = {https://scixplorer.org/abs/2026AJ....171...77Z}
}

@ARTICLE{Ochsenbein2000,
       author = {{Ochsenbein}, F. and {Bauer}, P. and {Marcout}, J.},
        title = "{The VizieR database of astronomical catalogues}",
      journal = {\aaps},
         year = 2000,
        month = apr,
       volume = {143},
        pages = {23-32},
          doi = {10.1051/aas:2000169},
archivePrefix = {arXiv},
       eprint = {astro-ph/0002122},
 primaryClass = {astro-ph},
       adsurl = {https://ui.adsabs.harvard.edu/abs/2000A&AS..143...23O}
}

@ARTICLE{Torres1999,
       author = {{Torres}, Guillermo},
        title = "{Substellar Companion Masses from Minimal Radial Velocity or Astrometric Information: a Monte Carlo Approach}",
      journal = {\pasp},
         year = 1999,
        month = feb,
       volume = {111},
       number = {756},
        pages = {169-176},
          doi = {10.1086/316313},
       adsurl = {https://ui.adsabs.harvard.edu/abs/1999PASP..111..169T}
}

@ARTICLE{bowlerPlanetsLowmassStars_2015,
       author = {{Bowler}, Brendan P. and {Liu}, Michael C. and {Shkolnik}, Evgenya L. and {Tamura}, Motohide},
        title = "{Planets around Low-mass Stars (PALMS). IV. The Outer Architecture of M Dwarf Planetary Systems}",
      journal = {\apjs},
         year = 2015,
        month = jan,
       volume = {216},
       number = {1},
          eid = {7},
        pages = {7},
          doi = {10.1088/0067-0049/216/1/7},
archivePrefix = {arXiv},
       eprint = {1411.3722},
 primaryClass = {astro-ph.EP},
       adsurl = {https://ui.adsabs.harvard.edu/abs/2015ApJS..216....7B}
}

@ARTICLE{Bowler2018,
       author = {{Bowler}, Brendan P. and {Dupuy}, Trent J. and {Endl}, Michael and {Cochran}, William D. and {MacQueen}, Phillip J. and {Fulton}, Benjamin J. and {Petigura}, Erik A. and {Howard}, Andrew W. and {Hirsch}, Lea and {Kratter}, Kaitlin M. and {Crepp}, Justin R. and {Biller}, Beth A. and {Johnson}, Marshall C. and {Wittenmyer}, Robert A.},
        title = "{Orbit and Dynamical Mass of the Late-T Dwarf GL 758 B}",
      journal = {\aj},
         year = 2018,
        month = apr,
       volume = {155},
       number = {4},
          eid = {159},
        pages = {159},
          doi = {10.3847/1538-3881/aab2a6},
archivePrefix = {arXiv},
       eprint = {1802.10126},
 primaryClass = {astro-ph.EP},
       adsurl = {https://ui.adsabs.harvard.edu/abs/2018AJ....155..159B}
}

@ARTICLE{Dong2014,
       author = {{Dong}, Subo and {Katz}, Boaz and {Socrates}, Aristotle},
        title = "{Warm Jupiters Need Close ``Friends'' for High-eccentricity Migration{\textemdash}a Stringent Upper Limit on the Perturber's Separation}",
      journal = {\apjl},
         year = 2014,
        month = jan,
       volume = {781},
       number = {1},
          eid = {L5},
        pages = {L5},
          doi = {10.1088/2041-8205/781/1/L5},
archivePrefix = {arXiv},
       eprint = {1309.0011},
 primaryClass = {astro-ph.EP},
       adsurl = {https://ui.adsabs.harvard.edu/abs/2014ApJ...781L...5D}
}

@ARTICLE{wright2023,
       author = {{Wright}, Gillian S. and {Rieke}, George H. and {Glasse}, Alistair and {Ressler}, Michael and {Garc{\'\i}a Mar{\'\i}n}, Macarena and {Aguilar}, Jonathan and {Alberts}, Stacey and {{\'A}lvarez-M{\'a}rquez}, Javier and {Argyriou}, Ioannis and {Banks}, Kimberly and {Baudoz}, Pierre and {Boccaletti}, Anthony and {Bouchet}, Patrice and {Bouwman}, Jeroen and {Brandl}, Bernard R. and {Breda}, David and {Bright}, Stacey and {Cale}, Steven and {Colina}, Luis and {Cossou}, Christophe and {Coulais}, Alain and {Cracraft}, Misty and {De Meester}, Wim and {Dicken}, Daniel and {Engesser}, Michael and {Etxaluze}, Mireya and {Fox}, Ori D. and {Friedman}, Scott and {Fu}, Henry and {Gasman}, Danny and {G{\'a}sp{\'a}r}, Andr{\'a}s and {Gastaud}, Ren{\'e} and {Geers}, Vincent and {Glauser}, Adrian Michael and {Gordon}, Karl D. and {Greene}, Thomas and {Greve}, Thomas R. and {Grundy}, Timothy and {G{\"u}del}, Manuel and {Guillard}, Pierre and {Haderlein}, Peter and {Hashimoto}, Ryan and {Henning}, Thomas and {Hines}, Dean and {Holler}, Bryan and {Detre}, {\"O}rs Hunor and {Jahromi}, Amir and {James}, Bryan and {Jones}, Olivia C. and {Justtanont}, Kay and {Kavanagh}, Patrick and {Kendrew}, Sarah and {Klaassen}, Pamela and {Krause}, Oliver and {Labiano}, Alvaro and {Lagage}, Pierre-Olivier and {Lambros}, Scott and {Larson}, Kirsten and {Law}, David and {Lee}, David and {Libralato}, Mattia and {Lorenzo Alverez}, Jose and {Meixner}, Margaret and {Morrison}, Jane and {Mueller}, Migo and {Murray}, Katherine and {Mycroft}, Matthew and {Myers}, Richard and {Nayak}, Omnarayani and {Naylor}, Bret and {Nickson}, Bryony and {Noriega-Crespo}, Alberto and {{\"O}stlin}, G{\"o}ran and {O'Sullivan}, Brian and {Ottens}, Richard and {Patapis}, Polychronis and {Penanen}, Konstantin and {Pietraszkiewicz}, Martin and {Ray}, Tom and {Regan}, Michael and {Roteliuk}, Anthony and {Royer}, Pierre and {Samara-Ratna}, Piyal and {Samuelson}, Bridget and {Sargent}, Beth A. and {Scheithauer}, Silvia and {Schneider}, Analyn and {Schreiber}, J{\"u}rgen and {Shaughnessy}, Bryan and {Sheehan}, Evan and {Shivaei}, Irene and {Sloan}, G.~C. and {Tamas}, Laszlo and {Teague}, Kelly and {Temim}, Tea and {Tikkanen}, Tuomo and {Tustain}, Samuel and {van Dishoeck}, Ewine F. and {Vandenbussche}, Bart and {Weilert}, Mark and {Whitehouse}, Paul and {Wolff}, Schuyler},
        title = "{The Mid-infrared Instrument for JWST and Its In-flight Performance}",
      journal = {\pasp},
         year = 2023,
        month = apr,
       volume = {135},
       number = {1046},
          eid = {048003},
        pages = {048003},
          doi = {10.1088/1538-3873/acbe66},
       adsurl = {https://ui.adsabs.harvard.edu/abs/2023PASP..135d8003W}
}

@ARTICLE{rouan2000,
       author = {{Rouan}, D. and {Riaud}, P. and {Boccaletti}, A. and {Cl{\'e}net}, Y. and {Labeyrie}, A.},
        title = "{The Four-Quadrant Phase-Mask Coronagraph. I. Principle}",
      journal = {\pasp},
         year = 2000,
        month = nov,
       volume = {112},
       number = {777},
        pages = {1479-1486},
          doi = {10.1086/317707},
       adsurl = {https://ui.adsabs.harvard.edu/abs/2000PASP..112.1479R}
}

@ARTICLE{boccaletti2015,
       author = {{Boccaletti}, A. and {Lagage}, P.-O. and {Baudoz}, P. and {Beichman}, C. and {Bouchet}, P. and {Cavarroc}, C. and {Dubreuil}, D. and {Glasse}, Alistair and {Glauser}, A.~M. and {Hines}, D.~C. and {Lajoie}, C.-P. and {Lebreton}, J. and {Perrin}, M.~D. and {Pueyo}, L. and {Reess}, J.~M. and {Rieke}, G.~H. and {Ronayette}, S. and {Rouan}, D. and {Soummer}, R. and {Wright}, G.~S.},
        title = "{The Mid-Infrared Instrument for the James Webb Space Telescope, V: Predicted Performance of the MIRI Coronagraphs}",
      journal = {\pasp},
         year = 2015,
        month = jul,
       volume = {127},
       number = {953},
        pages = {633},
          doi = {10.1086/682256},
archivePrefix = {arXiv},
       eprint = {1508.02352},
 primaryClass = {astro-ph.IM},
       adsurl = {https://ui.adsabs.harvard.edu/abs/2015PASP..127..633B}
}

@ARTICLE{boccaletti2022,
       author = {{Boccaletti}, A. and {Cossou}, C. and {Baudoz}, P. and {Lagage}, P.~O. and {Dicken}, D. and {Glasse}, A. and {Hines}, D.~C. and {Aguilar}, J. and {Detre}, O. and {Nickson}, B. and {Noriega-Crespo}, A. and {G{\'a}sp{\'a}r}, A. and {Labiano}, A. and {Stark}, C. and {Rouan}, D. and {Reess}, J.~M. and {Wright}, G.~S. and {Rieke}, G. and {Garcia Marin}, M. and {Lajoie}, C. and {Girard}, J. and {Perrin}, M. and {Soummer}, R. and {Pueyo}, L.},
        title = "{JWST/MIRI coronagraphic performances as measured on-sky}",
      journal = {\aap},
         year = 2022,
        month = nov,
       volume = {667},
          eid = {A165},
        pages = {A165},
          doi = {10.1051/0004-6361/202244578},
archivePrefix = {arXiv},
       eprint = {2207.11080},
 primaryClass = {astro-ph.IM},
       adsurl = {https://ui.adsabs.harvard.edu/abs/2022A&A...667A.165B}
}

@INPROCEEDINGS{soummer2014,
       author = {{Soummer}, R{\'e}mi and {Lajoie}, Charles-Philippe and {Pueyo}, Laurent and {Hines}, Dean C. and {Isaacs}, John C. and {Nelan}, Edmund P. and {Clampin}, Mark and {Perrin}, Marshall},
        title = "{Small-grid dithering strategy for improved coronagraphic performance with JWST}",
    booktitle = {Space Telescopes and Instrumentation 2014: Optical, Infrared, and Millimeter Wave},
         year = 2014,
       editor = {{Oschmann}, Jr., Jacobus M. and {Clampin}, Mark and {Fazio}, Giovanni G. and {MacEwen}, Howard A.},
       series = {Society of Photo-Optical Instrumentation Engineers (SPIE) Conference Series},
       volume = {9143},
        month = aug,
          eid = {91433V},
        pages = {91433V},
          doi = {10.1117/12.2057190},
       adsurl = {https://ui.adsabs.harvard.edu/abs/2014SPIE.9143E..3VS}
}

@INPROCEEDINGS{lajoie2016,
       author = {{Lajoie}, Charles-Philippe and {Soummer}, R{\'e}mi and {Pueyo}, Laurent and {Hines}, Dean C. and {Nelan}, Edmund P. and {Perrin}, Marshall and {Clampin}, Mark and {Isaacs}, John C.},
        title = "{Small-grid dithers for the JWST coronagraphs}",
    booktitle = {Space Telescopes and Instrumentation 2016: Optical, Infrared, and Millimeter Wave},
         year = 2016,
       editor = {{MacEwen}, Howard A. and {Fazio}, Giovanni G. and {Lystrup}, Makenzie and {Batalha}, Natalie and {Siegler}, Nicholas and {Tong}, Edward C.},
       series = {Society of Photo-Optical Instrumentation Engineers (SPIE) Conference Series},
       volume = {9904},
        month = jul,
          eid = {99045K},
        pages = {99045K},
          doi = {10.1117/12.2233032},
       adsurl = {https://ui.adsabs.harvard.edu/abs/2016SPIE.9904E..5KL}
}

@software{bushouse2026,
       author = {{Bushouse}, Howard and {Eisenhamer}, Jonathan and {Dencheva}, Nadia and {Davies}, James and {Greenfield}, Perry and {Morrison}, Jane and {Hodge}, Phil and {Simon}, Bernie and {Grumm}, David and {Droettboom}, Michael and {Slavich}, Edward and {Sosey}, Megan and {Pauly}, Tyler and {Miller}, Todd and {Jedrzejewski}, Robert and {Hack}, Warren and {Davis}, David and {Crawford}, Steven and {Law}, David and {Gordon}, Karl and {Regan}, Michael and {Cara}, Mihai and {MacDonald}, Ken and {Bradley}, Larry and {Shanahan}, Clare and {Jamieson}, William and {Teodoro}, Mairan and {Williams}, Thomas and {Pena-Guerrero}, Maria and {Graham}, Brett and {Molter}, Edward and {Brandt}, Timothy and {Hayes}, Christian and {Cooper}, Rachel and {Clarke}, Melanie and {Filippazzo}, Joseph},
        title = "{JWST Calibration Pipeline}",
         year = 2026,
        month = jul,
          eid = {10.5281/zenodo.21364698},
          doi = {10.5281/zenodo.21364698},
      version = {3.0.0},
    publisher = {Zenodo},
       adsurl = {https://ui.adsabs.harvard.edu/abs/2026zndo..21364698B}
}

@ARTICLE{soummer2012,
       author = {{Soummer}, R{\'e}mi and {Pueyo}, Laurent and {Larkin}, James},
        title = "{Detection and Characterization of Exoplanets and Disks Using Projections on Karhunen-Lo{\`e}ve Eigenimages}",
      journal = {\apjl},
         year = 2012,
        month = aug,
       volume = {755},
       number = {2},
          eid = {L28},
        pages = {L28},
          doi = {10.1088/2041-8205/755/2/L28},
archivePrefix = {arXiv},
       eprint = {1207.4197},
 primaryClass = {astro-ph.IM},
       adsurl = {https://ui.adsabs.harvard.edu/abs/2012ApJ...755L..28S}
}

@ARTICLE{pueyo2016,
       author = {{Pueyo}, Laurent},
        title = "{Detection and Characterization of Exoplanets using Projections on Karhunen Loeve Eigenimages: Forward Modeling}",
      journal = {\apj},
         year = 2016,
        month = jun,
       volume = {824},
       number = {2},
          eid = {117},
        pages = {117},
          doi = {10.3847/0004-637X/824/2/117},
archivePrefix = {arXiv},
       eprint = {1604.06097},
 primaryClass = {astro-ph.IM},
       adsurl = {https://ui.adsabs.harvard.edu/abs/2016ApJ...824..117P}
}

@INPROCEEDINGS{perrin2014,
       author = {{Perrin}, Marshall D. and {Sivaramakrishnan}, Anand and {Lajoie}, Charles-Philippe and {Elliott}, Erin and {Pueyo}, Laurent and {Ravindranath}, Swara and {Albert}, Lo{\"\i}c.},
        title = "{Updated point spread function simulations for JWST with WebbPSF}",
    booktitle = {Space Telescopes and Instrumentation 2014: Optical, Infrared, and Millimeter Wave},
         year = 2014,
       editor = {{Oschmann}, Jr., Jacobus M. and {Clampin}, Mark and {Fazio}, Giovanni G. and {MacEwen}, Howard A.},
       series = {Society of Photo-Optical Instrumentation Engineers (SPIE) Conference Series},
       volume = {9143},
        month = aug,
          eid = {91433X},
        pages = {91433X},
          doi = {10.1117/12.2056689},
       adsurl = {https://ui.adsabs.harvard.edu/abs/2014SPIE.9143E..3XP}
}

@ARTICLE{foremanmackey2013,
       author = {{Foreman-Mackey}, Daniel and {Hogg}, David W. and {Lang}, Dustin and {Goodman}, Jonathan},
        title = "{emcee: The MCMC Hammer}",
      journal = {\pasp},
         year = 2013,
        month = mar,
       volume = {125},
       number = {925},
        pages = {306},
          doi = {10.1086/670067},
archivePrefix = {arXiv},
       eprint = {1202.3665},
 primaryClass = {astro-ph.IM},
       adsurl = {https://ui.adsabs.harvard.edu/abs/2013PASP..125..306F}
}

@ARTICLE{mawet2014,
       author = {{Mawet}, D. and {Milli}, J. and {Wahhaj}, Z. and {Pelat}, D. and {Absil}, O. and {Delacroix}, C. and {Boccaletti}, A. and {Kasper}, M. and {Kenworthy}, M. and {Marois}, C. and {Mennesson}, B. and {Pueyo}, L.},
        title = "{Fundamental Limitations of High Contrast Imaging Set by Small Sample Statistics}",
      journal = {\apj},
         year = 2014,
        month = sep,
       volume = {792},
       number = {2},
          eid = {97},
        pages = {97},
          doi = {10.1088/0004-637X/792/2/97},
archivePrefix = {arXiv},
       eprint = {1407.2247},
 primaryClass = {astro-ph.IM},
       adsurl = {https://ui.adsabs.harvard.edu/abs/2014ApJ...792...97M}
}

@INPROCEEDINGS{lenzen2003,
       author = {{Lenzen}, Rainer and {Hartung}, Markus and {Brandner}, Wolfgang and {Finger}, Gert and {Hubin}, Norbert N. and {Lacombe}, Francois and {Lagrange}, Anne-Marie and {Lehnert}, Matthew D. and {Moorwood}, Alan F.~M. and {Mouillet}, David},
        title = "{NAOS-CONICA first on sky results in a variety of observing modes}",
    booktitle = {Instrument Design and Performance for Optical/Infrared Ground-based Telescopes},
         year = 2003,
       editor = {{Iye}, Masanori and {Moorwood}, Alan F.~M.},
       series = {Society of Photo-Optical Instrumentation Engineers (SPIE) Conference Series},
       volume = {4841},
        month = mar,
        pages = {944-952},
          doi = {10.1117/12.460044},
       adsurl = {https://ui.adsabs.harvard.edu/abs/2003SPIE.4841..944L}
}

@INPROCEEDINGS{rousset2003,
       author = {{Rousset}, Gerard and {Lacombe}, Francois and {Puget}, Pascal and {Hubin}, Norbert N. and {Gendron}, Eric and {Fusco}, Thierry and {Arsenault}, Robin and {Charton}, Julien and {Feautrier}, Philippe and {Gigan}, Pierre and {Kern}, Pierre Y. and {Lagrange}, Anne-Marie and {Madec}, Pierre-Yves and {Mouillet}, David and {Rabaud}, Didier and {Rabou}, Patrick and {Stadler}, Eric and {Zins}, Gerard},
        title = "{NAOS, the first AO system of the VLT: on-sky performance}",
    booktitle = {Adaptive Optical System Technologies II},
         year = 2003,
       editor = {{Wizinowich}, Peter L. and {Bonaccini}, Domenico},
       series = {Society of Photo-Optical Instrumentation Engineers (SPIE) Conference Series},
       volume = {4839},
        month = feb,
        pages = {140-149},
          doi = {10.1117/12.459332},
       adsurl = {https://ui.adsabs.harvard.edu/abs/2003SPIE.4839..140R}
}

@ARTICLE{Golovin2023,
       author = {{Golovin}, Alex and {Reffert}, Sabine and {Just}, Andreas and {Jordan}, Stefan and {Vani}, Akash and {Jahrei{\ss}}, Hartmut},
        title = "{The Fifth Catalogue of Nearby Stars (CNS5)}",
      journal = {\aap},
         year = 2023,
        month = feb,
       volume = {670},
          eid = {A19},
        pages = {A19},
          doi = {10.1051/0004-6361/202244250},
archivePrefix = {arXiv},
       eprint = {2211.01449},
 primaryClass = {astro-ph.SR},
       adsurl = {https://ui.adsabs.harvard.edu/abs/2023A&A...670A..19G}
}

@ARTICLE{Laughlin2004,
       author = {{Laughlin}, Gregory and {Bodenheimer}, Peter and {Adams}, Fred C.},
        title = "{The Core Accretion Model Predicts Few Jovian-Mass Planets Orbiting Red Dwarfs}",
      journal = {\apjl},
         year = 2004,
        month = sep,
       volume = {612},
       number = {1},
        pages = {L73-L76},
          doi = {10.1086/424384},
archivePrefix = {arXiv},
       eprint = {astro-ph/0407309},
 primaryClass = {astro-ph},
       adsurl = {https://ui.adsabs.harvard.edu/abs/2004ApJ...612L..73L}
}

@ARTICLE{Pass2023,
       author = {{Pass}, Emily K. and {Winters}, Jennifer G. and {Charbonneau}, David and {Irwin}, Jonathan M. and {Latham}, David W. and {Berlind}, Perry and {Calkins}, Michael L. and {Esquerdo}, Gilbert A. and {Mink}, Jessica},
        title = "{Mid-to-late M Dwarfs Lack Jupiter Analogs}",
      journal = {\aj},
         year = 2023,
        month = jul,
       volume = {166},
       number = {1},
          eid = {11},
        pages = {11},
          doi = {10.3847/1538-3881/acd349},
archivePrefix = {arXiv},
       eprint = {2305.19357},
 primaryClass = {astro-ph.EP},
       adsurl = {https://ui.adsabs.harvard.edu/abs/2023AJ....166...11P}
}

@ARTICLE{Gan2025,
       author = {{Gan}, Tianjun and {Theissen}, Christopher A. and {Wang}, Sharon X. and {Burgasser}, Adam J. and {Mao}, Shude},
        title = "{Metallicity Dependence of Giant Planets around M Dwarfs}",
      journal = {\apjs},
         year = 2025,
        month = feb,
       volume = {276},
       number = {2},
          eid = {47},
        pages = {47},
          doi = {10.3847/1538-4365/ad9c65},
archivePrefix = {arXiv},
       eprint = {2412.06137},
 primaryClass = {astro-ph.EP},
       adsurl = {https://ui.adsabs.harvard.edu/abs/2025ApJS..276...47G}
}

@ARTICLE{Gonzalez1997,
       author = {{Gonzalez}, Guillermo},
        title = "{The stellar metallicity-giant planet connection}",
      journal = {\mnras},
         year = 1997,
        month = feb,
       volume = {285},
       number = {2},
        pages = {403-412},
          doi = {10.1093/mnras/285.2.403},
       adsurl = {https://ui.adsabs.harvard.edu/abs/1997MNRAS.285..403G}
}

@ARTICLE{Apps2010,
       author = {{Apps}, Kevin and {Clubb}, Kelsey I. and {Fischer}, Debra A. and {Gaidos}, Eric and {Howard}, Andrew and {Johnson}, John A. and {Marcy}, Geoffrey W. and {Isaacson}, Howard and {Giguere}, Matthew J. and {Valenti}, Jeff A. and et al.},
        title = "{M2K: I. A Jupiter-Mass Planet Orbiting the M3V Star HIP 79431}",
      journal = {\pasp},
         year = 2010,
        month = feb,
       volume = {122},
       number = {888},
        pages = {156},
          doi = {10.1086/651058},
archivePrefix = {arXiv},
       eprint = {1001.1174},
 primaryClass = {astro-ph.EP},
       adsurl = {https://ui.adsabs.harvard.edu/abs/2010PASP..122..156A}
}

@ARTICLE{Morgan2025,
       author = {{Morgan}, Marvin and {Bowler}, Brendan P. and {Tran}, Quang H. and {Wittenmyer}, Robert A. and {Wright}, Duncan J. and {Zhou}, George and {Fairnington}, Tyler R.},
        title = "{Exploring Warm Jupiter Migration Pathways with Eccentricities. I. Catalog of Uniform Keplerian Fits to Radial Velocities of 200 Warm Jupiters}",
      journal = {\apjs},
         year = 2025,
        month = oct,
       volume = {280},
       number = {2},
          eid = {76},
        pages = {76},
          doi = {10.3847/1538-4365/adf55d},
archivePrefix = {arXiv},
       eprint = {2510.02564},
 primaryClass = {astro-ph.EP},
       adsurl = {https://ui.adsabs.harvard.edu/abs/2025ApJS..280...76M}
}

@ARTICLE{Butler2017,
       author = {{Butler}, R. Paul and {Vogt}, Steven S. and {Laughlin}, Gregory and {Burt}, Jennifer A. and {Rivera}, Eugenio J. and {Tuomi}, Mikko and {Teske}, Johanna and {Arriagada}, Pamela and {Diaz}, Matias and {Holden}, Brad and et al.},
        title = "{The LCES HIRES/Keck Precision Radial Velocity Exoplanet Survey}",
      journal = {\aj},
         year = 2017,
        month = may,
       volume = {153},
       number = {5},
          eid = {208},
        pages = {208},
          doi = {10.3847/1538-3881/aa66ca},
archivePrefix = {arXiv},
       eprint = {1702.03571},
 primaryClass = {astro-ph.EP},
       adsurl = {https://ui.adsabs.harvard.edu/abs/2017AJ....153..208B}
}

@ARTICLE{VanZandt2024,
       author = {{Van Zandt}, Judah and {Petigura}, Erik A.},
        title = "{ethraid: A Simple Method for Characterizing Long-period Companions Using Doppler, Astrometric, and Imaging Constraints}",
      journal = {\aj},
         year = 2024,
        month = jun,
       volume = {167},
       number = {6},
          eid = {250},
        pages = {250},
          doi = {10.3847/1538-3881/ad390b},
archivePrefix = {arXiv},
       eprint = {2403.16340},
 primaryClass = {astro-ph.EP},
       adsurl = {https://ui.adsabs.harvard.edu/abs/2024AJ....167..250V}
}

@ARTICLE{IdaLin2005,
       author = {{Ida}, S. and {Lin}, D.~N.~C.},
        title = "{Toward a Deterministic Model of Planetary Formation. III. Mass Distribution of Short-Period Planets around Stars of Various Masses}",
      journal = {\apj},
         year = 2005,
        month = jun,
       volume = {626},
       number = {2},
        pages = {1045-1060},
          doi = {10.1086/429953},
archivePrefix = {arXiv},
       eprint = {astro-ph/0502566},
 primaryClass = {astro-ph},
       adsurl = {https://ui.adsabs.harvard.edu/abs/2005ApJ...626.1045I}
}

@ARTICLE{KennedyKenyon2008,
       author = {{Kennedy}, Grant M. and {Kenyon}, Scott J.},
        title = "{Planet Formation around Stars of Various Masses: The Snow Line and the Frequency of Giant Planets}",
      journal = {\apj},
         year = 2008,
        month = jan,
       volume = {673},
       number = {1},
        pages = {502-512},
          doi = {10.1086/524130},
archivePrefix = {arXiv},
       eprint = {0710.1065},
 primaryClass = {astro-ph},
       adsurl = {https://ui.adsabs.harvard.edu/abs/2008ApJ...673..502K}
}

@ARTICLE{Lecar2006,
       author = {{Lecar}, M. and {Podolak}, M. and {Sasselov}, D. and {Chiang}, E.},
        title = "{On the Location of the Snow Line in a Protoplanetary Disk}",
      journal = {\apj},
         year = 2006,
        month = apr,
       volume = {640},
       number = {2},
        pages = {1115-1118},
          doi = {10.1086/500287},
archivePrefix = {arXiv},
       eprint = {astro-ph/0602217},
 primaryClass = {astro-ph},
       adsurl = {https://ui.adsabs.harvard.edu/abs/2006ApJ...640.1115L}
}

@ARTICLE{DongHuangTESS2021,
       author = {{Dong}, Jiayin and {Huang}, Chelsea X. and {Dawson}, Rebekah I. and {Foreman-Mackey}, Daniel and {Collins}, Karen A. and {Quinn}, Samuel N. and {Lissauer}, Jack J. and {Beatty}, Thomas and {Quarles}, Billy and {Sha}, Lizhou and {Shporer}, Avi and {Guo}, Zhao and {Kane}, Stephen R. and {Abe}, Lyu and {Barkaoui}, Khalid and {Benkhaldoun}, Zouhair and {Brahm}, Rafael and {Bouchy}, Fran{\c{c}}ois and {Carmichael}, Theron W. and {Collins}, Kevin I. and {Conti}, Dennis M. and {Crouzet}, Nicolas and {Dransfield}, Georgina and {Evans}, Phil and {Gan}, Tianjun and {Ghachoui}, Mourad and {Gillon}, Micha{\"e}l and {Grieves}, Nolan and {Guillot}, Tristan and {Hellier}, Coel and {Jehin}, Emmanu{\"e}l and {Jensen}, Eric L.~N. and {Jord{\'a}n}, Andres and {Kamler}, Jacob and {Kielkopf}, John F. and {M{\'e}karnia}, Djamel and {Nielsen}, Louise D. and {Pozuelos}, Francisco J. and {Radford}, Don J. and {Schmider}, Fran{\c{c}}ois-Xavier and {Schwarz}, Richard P. and {Stockdale}, Chris and {Tan}, Thiam-Guan and {Timmermans}, Mathilde and {Triaud}, Amaury H.~M.~J. and {Wang}, Gavin and {Ricker}, George and {Vanderspek}, Roland and {Latham}, David W. and {Seager}, Sara and {Winn}, Joshua N. and {Jenkins}, Jon M. and {Mireles}, Ismael and {Yahalomi}, Daniel A. and {Morgan}, Edward H. and {Vezie}, Michael and {Quintana}, Elisa V. and {Rose}, Mark E. and {Smith}, Jeffrey C. and {Shiao}, Bernie},
        title = "{Warm Jupiters in TESS Full-frame Images: A Catalog and Observed Eccentricity Distribution for Year 1}",
      journal = {\apjs},
         year = 2021,
        month = jul,
       volume = {255},
       number = {1},
          eid = {6},
        pages = {6},
          doi = {10.3847/1538-4365/abf73c},
archivePrefix = {arXiv},
       eprint = {2104.01970},
 primaryClass = {astro-ph.EP},
       adsurl = {https://ui.adsabs.harvard.edu/abs/2021ApJS..255....6D}
}

@ARTICLE{Ribas2023,
       author = {{Ribas}, I. and {Reiners}, A. and {Zechmeister}, M. and {Caballero}, J.~A. and {Morales}, J.~C. and {Sabotta}, S. and {Baroch}, D. and {Amado}, P.~J. and {Quirrenbach}, A. and {Abril}, M. and et al.},
        title = "{The CARMENES search for exoplanets around M dwarfs. Guaranteed time observations Data Release 1 (2016-2020)}",
      journal = {\aap},
         year = 2023,
        month = feb,
       volume = {670},
          eid = {A139},
        pages = {A139},
          doi = {10.1051/0004-6361/202244879},
archivePrefix = {arXiv},
       eprint = {2302.10528},
 primaryClass = {astro-ph.EP},
       adsurl = {https://ui.adsabs.harvard.edu/abs/2023A&A...670A.139R}
}

@ARTICLE{Mignon2025,
       author = {{Mignon}, L. and {Delfosse}, X. and {Meunier}, N. and {Chaverot}, G. and {Burn}, R. and {Bonfils}, X. and {Bouchy}, F. and {Astudillo-Defru}, N. and {Lo Curto}, G. and {Gaisne}, G. and et al.},
        title = "{Radial velocity homogeneous analysis of M dwarfs observed with HARPS: II. Detection limits and planetary occurrence statistics}",
      journal = {\aap},
         year = 2025,
        month = aug,
       volume = {700},
          eid = {A146},
        pages = {A146},
          doi = {10.1051/0004-6361/202451142},
archivePrefix = {arXiv},
       eprint = {2502.06553},
 primaryClass = {astro-ph.EP},
       adsurl = {https://ui.adsabs.harvard.edu/abs/2025A&A...700A.146M}
}

@ARTICLE{Petrovich2016,
       author = {{Petrovich}, Cristobal and {Tremaine}, Scott},
        title = "{Warm Jupiters from Secular Planet-Planet Interactions}",
      journal = {\apj},
         year = 2016,
        month = oct,
       volume = {829},
       number = {2},
          eid = {132},
        pages = {132},
          doi = {10.3847/0004-637X/829/2/132},
archivePrefix = {arXiv},
       eprint = {1604.00010},
 primaryClass = {astro-ph.EP},
       adsurl = {https://ui.adsabs.harvard.edu/abs/2016ApJ...829..132P}
}

@ARTICLE{DawsonChiang2014,
       author = {{Dawson}, Rebekah I. and {Chiang}, Eugene},
        title = "{A class of warm Jupiters with mutually inclined, apsidally misaligned close friends}",
      journal = {Science},
         year = 2014,
        month = oct,
       volume = {346},
       number = {6206},
        pages = {212-216},
          doi = {10.1126/science.1256943},
archivePrefix = {arXiv},
       eprint = {1410.2604},
 primaryClass = {astro-ph.EP},
       adsurl = {https://ui.adsabs.harvard.edu/abs/2014Sci...346..212D}
}

@ARTICLE{Potter2002,
       author = {{Potter}, D. and {Mart{\'\i}n}, E.~L. and {Cushing}, M.~C. and {Baudoz}, P. and {Brandner}, W. and {Guyon}, O. and {Neuh{\"a}user}, R.},
        title = "{Hokupa'a-Gemini Discovery of Two Ultracool Companions to the Young Star HD 130948}",
      journal = {\apjl},
         year = 2002,
        month = mar,
       volume = {567},
       number = {2},
        pages = {L133-L136},
          doi = {10.1086/339999},
archivePrefix = {arXiv},
       eprint = {astro-ph/0201431},
 primaryClass = {astro-ph},
       adsurl = {https://ui.adsabs.harvard.edu/abs/2002ApJ...567L.133P}
}

@ARTICLE{Liu2005,
       author = {{Liu}, Michael C. and {Leggett}, S.~K.},
        title = "{Kelu-1 Is a Binary L Dwarf: First Brown Dwarf Science from Laser Guide Star Adaptive Optics}",
      journal = {\apj},
         year = 2005,
        month = nov,
       volume = {634},
       number = {1},
        pages = {616-624},
          doi = {10.1086/496915},
archivePrefix = {arXiv},
       eprint = {astro-ph/0508082},
 primaryClass = {astro-ph},
       adsurl = {https://ui.adsabs.harvard.edu/abs/2005ApJ...634..616L}
}

@ARTICLE{Liu2006,
       author = {{Liu}, Michael C. and {Leggett}, S.~K. and {Golimowski}, David A. and {Chiu}, Kuenley and {Fan}, Xiaohui and {Geballe}, T.~R. and {Schneider}, Donald P. and {Brinkmann}, J.},
        title = "{SDSS J1534+1615AB: A Novel T Dwarf Binary Found with Keck Laser Guide Star Adaptive Optics and the Potential Role of Binarity in the L/T Transition}",
      journal = {\apj},
         year = 2006,
        month = aug,
       volume = {647},
       number = {2},
        pages = {1393-1404},
          doi = {10.1086/505561},
archivePrefix = {arXiv},
       eprint = {astro-ph/0605037},
 primaryClass = {astro-ph},
       adsurl = {https://ui.adsabs.harvard.edu/abs/2006ApJ...647.1393L}
}

@ARTICLE{Xuan2024,
       author = {{Xuan}, Jerry W. and {M{\'e}rand}, A. and {Thompson}, W. and {Zhang}, Y. and {Lacour}, S. and {Blakely}, D. and {Mawet}, D. and {Oppenheimer}, R. and {Kammerer}, J. and {Batygin}, K. and et al.},
        title = "{The cool brown dwarf Gliese 229 B is a close binary}",
      journal = {\nat},
         year = 2024,
        month = oct,
       volume = {634},
       number = {8036},
        pages = {1070-1074},
          doi = {10.1038/s41586-024-08064-x},
archivePrefix = {arXiv},
       eprint = {2410.11953},
 primaryClass = {astro-ph.SR},
       adsurl = {https://ui.adsabs.harvard.edu/abs/2024Natur.634.1070X}
}

@ARTICLE{Liu2008,
       author = {{Liu}, Michael C. and {Dupuy}, Trent J. and {Ireland}, Michael J.},
        title = "{Keck Laser Guide Star Adaptive Optics Monitoring of 2MASS J15344984-2952274AB: First Dynamical Mass Determination of a Binary T Dwarf}",
      journal = {\apj},
         year = 2008,
        month = dec,
       volume = {689},
       number = {1},
        pages = {436-460},
          doi = {10.1086/591837},
archivePrefix = {arXiv},
       eprint = {0807.0238},
 primaryClass = {astro-ph},
       adsurl = {https://ui.adsabs.harvard.edu/abs/2008ApJ...689..436L}
}

@ARTICLE{Dupuy2014,
       author = {{Dupuy}, Trent J. and {Liu}, Michael C. and {Ireland}, Michael J.},
        title = "{New Evidence for a Substellar Luminosity Problem: Dynamical Mass for the Brown Dwarf Binary Gl 417BC}",
      journal = {\apj},
         year = 2014,
        month = aug,
       volume = {790},
       number = {2},
          eid = {133},
        pages = {133},
          doi = {10.1088/0004-637X/790/2/133},
archivePrefix = {arXiv},
       eprint = {1406.1184},
 primaryClass = {astro-ph.SR},
       adsurl = {https://ui.adsabs.harvard.edu/abs/2014ApJ...790..133D}
}

@ARTICLE{Dupuy2009,
       author = {{Dupuy}, Trent J. and {Liu}, Michael C. and {Ireland}, Michael J.},
        title = "{Dynamical Mass of the Substellar Benchmark Binary HD 130948BC}",
      journal = {\apj},
         year = 2009,
        month = feb,
       volume = {692},
       number = {1},
        pages = {729-752},
          doi = {10.1088/0004-637X/692/1/729},
archivePrefix = {arXiv},
       eprint = {0807.2450},
 primaryClass = {astro-ph},
       adsurl = {https://ui.adsabs.harvard.edu/abs/2009ApJ...692..729D}
}

@ARTICLE{Koerner1999,
       author = {{Koerner}, D.~W. and {Kirkpatrick}, J. Davy and
                 {McElwain}, M.~W. and {Bonaventura}, N.~R.},
        title = "{Keck Imaging of Binary L Dwarfs}",
      journal = {\apjl},
         year = 1999,
        month = nov,
       volume = {526},
       number = {1},
        pages = {L25--L28},
          doi = {10.1086/312367},
archivePrefix = {arXiv},
       eprint = {astro-ph/9909364},
 primaryClass = {astro-ph},
       adsurl = {https://ui.adsabs.harvard.edu/abs/1999ApJ...526L..25K}
}

@ARTICLE{Martin2000,
       author = {{Mart{\'\i}n}, E.~L. and {Koresko}, C.~D. and
                 {Kulkarni}, S.~R. and {Lane}, B.~F. and
                 {Wizinowich}, P.~L.},
        title = "{The Discovery of a Companion to the Very Cool Dwarf
                  Gliese 569B with the Keck Adaptive Optics Facility}",
      journal = {\apjl},
         year = 2000,
        month = jan,
       volume = {529},
       number = {1},
        pages = {L37--L40},
          doi = {10.1086/312450},
archivePrefix = {arXiv},
       eprint = {astro-ph/9911286},
 primaryClass = {astro-ph},
       adsurl = {https://ui.adsabs.harvard.edu/abs/2000ApJ...529L..37M}
}

@ARTICLE{Lane2001,
       author = {{Lane}, B.~F. and {Zapatero Osorio}, M.~R. and
                 {Britton}, M.~C. and {Mart{\'\i}n}, E.~L. and
                 {Kulkarni}, S.~R.},
        title = "{The Orbit of the Brown Dwarf Binary Gliese 569B}",
      journal = {\apj},
         year = 2001,
        month = oct,
       volume = {560},
       number = {1},
        pages = {390--399},
          doi = {10.1086/322506},
archivePrefix = {arXiv},
       eprint = {astro-ph/0106267},
 primaryClass = {astro-ph},
       adsurl = {https://ui.adsabs.harvard.edu/abs/2001ApJ...560..390L}
}

@ARTICLE{Gelino2006,
       author = {{Gelino}, Christopher R. and {Kulkarni}, S.~R. and
                 {Stephens}, Denise C.},
        title = "{Evidence of Orbital Motion in the Binary Brown Dwarf
                  Kelu-1AB}",
      journal = {\pasp},
         year = 2006,
        month = apr,
       volume = {118},
       number = {842},
        pages = {611--616},
          doi = {10.1086/502985},
archivePrefix = {arXiv},
       eprint = {astro-ph/0508164},
 primaryClass = {astro-ph},
       adsurl = {https://ui.adsabs.harvard.edu/abs/2006PASP..118..611G}
}

@ARTICLE{Dupuy2017,
       author = {{Dupuy}, Trent J. and {Liu}, Michael C.},
        title = "{Individual Dynamical Masses of Ultracool Dwarfs}",
      journal = {\apjs},
         year = 2017,
        month = aug,
       volume = {231},
       number = {2},
          eid = {15},
        pages = {15},
          doi = {10.3847/1538-4365/aa5e4c},
archivePrefix = {arXiv},
       eprint = {1703.05775},
 primaryClass = {astro-ph.SR},
       adsurl = {https://ui.adsabs.harvard.edu/abs/2017ApJS..231...15D}
}

@ARTICLE{Scholz2003,
   author = {{Scholz}, R.-D. and {McCaughrean}, M.~J. and {Lodieu}, N. and {Kuhlbrodt}, B.},
    title = "{$\varepsilon$ Indi B: A new benchmark T dwarf}",
  journal = {\aap},
     year = 2003, month = feb, volume = {398}, pages = {L29-L33},
      doi = {10.1051/0004-6361:20021847},
   adsurl = {https://ui.adsabs.harvard.edu/abs/2003A&A...398L..29S}
}

@ARTICLE{McCaughrean2004,
   author = {{McCaughrean}, M.~J. and {Close}, L.~M. and {Scholz}, R.-D. and {Lenzen}, R. and {Biller}, B. and {Brandner}, W. and {Hartung}, M. and {Lodieu}, N.},
    title = "{$\varepsilon$ Indi Ba,Bb: The nearest binary brown dwarf}",
  journal = {\aap},
     year = 2004, month = jan, volume = {413}, pages = {1029-1036},
      doi = {10.1051/0004-6361:20034292},
   adsurl = {https://ui.adsabs.harvard.edu/abs/2004A&A...413.1029M}
}

@ARTICLE{IdaLin2004,
       author = {{Ida}, S. and {Lin}, D.~N.~C.},
        title = "{Toward a Deterministic Model of Planetary Formation. I. A Desert in the Mass and Semimajor Axis Distributions of Extrasolar Planets}",
      journal = {\apj},
         year = 2004,
        month = mar,
       volume = {604},
       number = {1},
        pages = {388-413},
          doi = {10.1086/381724},
archivePrefix = {arXiv},
       eprint = {astro-ph/0312144},
 primaryClass = {astro-ph},
       adsurl = {https://ui.adsabs.harvard.edu/abs/2004ApJ...604..388I}
}

@ARTICLE{JuricTremaine2008,
       author = {{Juri{\'c}}, Mario and {Tremaine}, Scott},
        title = "{Dynamical Origin of Extrasolar Planet Eccentricity Distribution}",
      journal = {\apj},
         year = 2008,
        month = oct,
       volume = {686},
       number = {1},
        pages = {603-620},
          doi = {10.1086/590047},
archivePrefix = {arXiv},
       eprint = {astro-ph/0703160},
 primaryClass = {astro-ph},
       adsurl = {https://ui.adsabs.harvard.edu/abs/2008ApJ...686..603J}
}

@article{allard2012,
  author = {Allard, F. and Homeier, D. and Freytag, B.},
  title = {{Models of very-low-mass stars, brown dwarfs and exoplanets}},
  year = {2012},
  journal = {Philosophical Transactions of the Royal Society A: Mathematical, Physical and Engineering Sciences},
  volume = {370},
  number = {1968},
  pages = {2765--2777},
  doi = {10.1098/rsta.2011.0269},
  url = {https://doi.org/10.1098/rsta.2011.0269}
}

@article{bohlin2020,
  author = {Bohlin, Ralph C. and Hubeny, Ivan and Rauch, Thomas},
  title = {{New Grids of Pure-hydrogen White Dwarf NLTE Model Atmospheres and the HST/STIS Flux Calibration}},
  year = {2020},
  journal = {The Astronomical Journal},
  volume = {160},
  number = {1},
  pages = {21},
  doi = {10.3847/1538-3881/ab94b4},
  url = {https://doi.org/10.3847/1538-3881/ab94b4}
}

@misc{cutri2013,
  author = {Cutri, R. M. and Wright, E. L. and Conrow, T. and others},
  title = {{Explanatory Supplement to the AllWISE Data Release Products}},
  year = {2013},
  howpublished = {IPAC/Caltech},
  url = {https://irsa.ipac.caltech.edu/data/WISE/docs/release/AllWISE/expsup/}
}

@article{skrutskie2006,
  author = {Skrutskie, M. F. and Cutri, R. M. and Stiening, R. and Weinberg, M. D. and Schneider, S. and Carpenter, J. M. and Beichman, C. and Capps, R. and Chester, T. and Elias, J. and Huchra, J. and Liebert, J. and Lonsdale, C. and Monet, D. G. and Price, S. and Seitzer, P. and Jarrett, T. and Kirkpatrick, J. D. and Gizis, J. E. and Howard, E. and Evans, T. and Fowler, J. and Fullmer, L. and Hurt, R. and Light, R. and Kopan, E. L. and Marsh, K. A. and McCallon, H. L. and Tam, R. and Van Dyk, S. and Wheelock, S.},
  title = {{The Two Micron All Sky Survey (2MASS)}},
  year = {2006},
  journal = {The Astronomical Journal},
  volume = {131},
  number = {2},
  pages = {1163--1183},
  doi = {10.1086/498708},
  url = {https://doi.org/10.1086/498708}
}

@misc{Rodrigo2012,
  author = {Rodrigo, C. and Solano, E. and Bayo, A.},
  title = {{The SVO Filter Profile Service}},
  year = {2012},
  url = {https://ui.adsabs.harvard.edu/abs/2012ivoa.rept.1015R/abstract}
}

@ARTICLE{Astropy2013,
   author = {{Astropy Collaboration} and {Robitaille}, T.~P. and {Tollerud}, E.~J. and
    {Greenfield}, P. and {Droettboom}, M. and {Bray}, E. and {Aldcroft}, T. and
    {Davis}, M. and {Ginsburg}, A. and {Price-Whelan}, A.~M. and
    {Kerzendorf}, W.~E. and {Conley}, A. and {Crighton}, N. and
    {Barbary}, K. and {Muna}, D. and {Ferguson}, H. and {Grollier}, F. and
    {Parikh}, M.~M. and {Nair}, P.~H. and {Unther}, H.~M. and {Deil}, C. and
    {Woillez}, J. and {Conseil}, S. and {Kramer}, R. and {Turner}, J.~E.~H. and
    {Singer}, L. and {Fox}, R. and {Weaver}, B.~A. and {Zabalza}, V. and
    {Edwards}, Z.~I. and {Azalee Bostroem}, K. and {Burke}, D.~J. and
    {Casey}, A.~R. and {Crawford}, S.~M. and {Dencheva}, N. and
    {Ely}, J. and {Jenness}, T. and {Labrie}, K. and {Lian Lim}, P. and
    {Pierfederici}, F. and {Pontzen}, A. and {Ptak}, A. and {Refsdal}, B. and
    {Servillat}, M. and {Streicher}, O.},
    title = "{Astropy: A community Python package for astronomy}",
  journal = {\aap},
     year = 2013,
    month = oct,
   volume = 558,
      eid = {A33},
    pages = {A33},
      doi = {10.1051/0004-6361/201322068},
   adsurl = {https://ui.adsabs.harvard.edu/abs/2013A%26A...558A..33A}
}
\bibliographystyle{aasjournal}

\end{document}